\documentclass[lettersize,journal]{IEEEtran}
\usepackage{amsmath,amsfonts}
\usepackage{algorithmic}
\usepackage{amssymb}
\usepackage{algorithm}
\usepackage{array}
\usepackage{multirow}
\usepackage[caption=false,font=footnotesize]{subfig}
\usepackage{textcomp}
\usepackage{stfloats}
\usepackage{comment}
\usepackage{mathtools}
\usepackage{xcolor}
\usepackage{url}
\usepackage{threeparttable}
\usepackage{verbatim}
\usepackage{graphicx}
\usepackage{tabularx}
\usepackage{enumitem}
\usepackage{cite}
\usepackage[colorlinks=true,linkcolor=blue,citecolor=blue,urlcolor=blue]{hyperref}
\usepackage{ragged2e}
\begin{document}

\title{\textbf{PHASE}: \textbf{Ph}ysics-based \textbf{A}nalytical+Neural Model of Current-based CiM Arrays for Rapid DNN Accuracy Evaluation and Design \textbf{S}pace \textbf{E}xploration}

\author{Saptashwa Bhattacharjee, Sumeet Kumar Gupta,~\IEEEmembership{Senior Member,~IEEE}
\thanks{This work was supported by Semiconductor Research Corporation (SRC)/Defense Advanced Research Projects Agency (DARPA)-funded JUMP Center for the Co-Design of Cognitive Systems (COCOSYS) and NSF. Corresponding author: Saptashwa Bhattacharjee.

The authors are with the Elmore Family School of Electrical and Computer Engineering, Purdue University, West Lafayette, IN 47907 USA (e-mail:bhatt158@purdue.edu; guptask@purdue.edu).}}

\maketitle

\begin{abstract}
Compute-in-Memory (CiM) has shown immense promise for Deep Neural Network (DNN) accelerators, but hardware non-idealities arising from parasitic resistances, device nonlinearities, variability, and drift can impair inference accuracy. Optimizing CiM designs, therefore, requires extensive cross-layer design space exploration (DSE), demanding fast and accurate evaluation tools. Existing non-ideality evaluation frameworks for current-based CiM offer either speed or rigor, but not both. To address this gap, this work presents \textit{PHASE}, a physics-based hybrid analytical-neural framework for fast and accurate evaluation of crossbar non-idealities, enabling rapid DSE of current-based CiM. \textit{PHASE} centers on a sensitivity-based analytical framework (\textit{SCOPE}), initialized using a data-free, reduced-order Physics-Informed Neural Network with analytical reconstruction (\textit{ROPE}). \textit{PHASE} avoids iterative circuit simulations and labeled training data while capturing layout-aware interconnect parasitics and nonlinear memory-cell behavior. Comprehensive validation for SRAM-, RRAM- and FeFET-based arrays shows that \textit{PHASE} closely matches the rigorous framework of~\cite{11008637}, while achieving a $\sim$\textit{24.5}$\times$ average DNN inference speedup and outperforming alternative modeling approaches in accuracy and runtime. Leveraging its computational efficiency, we demonstrate the capabilities of \textit{PHASE} in enabling rapid cross-layer DSE across operating conditions, layout choices, and memory technologies, including process variations, conductance drift, and multilevel storage.
\end{abstract}

\begin{IEEEkeywords}
Compute-in-Memory, Non-Ideality Modeling, Physics-Informed Neural Network, Evaluation Framework, Hardware-Aware DNN Inference, Design Space Exploration
\end{IEEEkeywords}


\section{Introduction}
\label{Intro}
\IEEEPARstart{M}{achine} Learning (ML) has become the key driver for applications such as image recognition, object detection, and natural language processing, with much of its recent success enabled by Deep Neural Networks (DNNs). The computation in DNNs is dominated by Matrix-Vector Multiplication (MVM) \cite{8863962}, whose frequent movement of large weight matrices between memory and processing units results in the well-known Von Neumann bottleneck.

Compute-in-Memory (CiM) addresses this challenge by performing computation directly within memory arrays, significantly reducing the energy and latency overhead of data movement~\cite{10.1145/3007787.3001140}. Existing CiM architectures can be broadly classified into Digital CiM (DCiM), charge-based CiM, and current-based CiM. DCiM \cite{10417860} performs multiplication and accumulation using digital logic, offering near-ideal accuracy at the cost of significant area and energy overhead from adder trees. However, DCiM may not be directly suitable for several non-volatile memories. Charge-based CiM offers high area and energy efficiency but suffers from ADC quantization noise at low sense margins~\cite{10371329}. Also, like DCiM, it is not amenable to all memory technologies. In contrast, current-based CiM is generically applicable across various memory technologies~\cite{10371329}, achieves high energy efficiency and computational density, and seamlessly supports multi-bit weight storage~\cite{11202915}. However, array parasitic resistances introduce IR drops and data-dependent nonlinearities~\cite{9218688} that degrade inference accuracy, particularly at advanced technology nodes where interconnect resistance becomes more pronounced~\cite{9467160, 7175620}. Consequently, memory cells/arrays must be designed to manage IR drop and device nonlinearity for high sense margins~\cite{10933557}.

For that, memory technology parameters may need to be co-optimized with circuit design knobs such as array dimension, bias voltages, interconnect routing, and others. This results in a large design space with various trade-offs impacting CiM robustness in different ways. Identifying design points that maximize DNN inference accuracy, therefore, requires cross-layer design space exploration (DSE), for which there is a need for an efficient simulation framework applicable to diverse memory technologies. Although SPICE simulations accurately capture the array non-idealities, their prohibitive runtime and incompatibility with PyTorch-based inference simulation engines make them impractical for large-scale DSE. This motivates the need for efficient, yet accurate models of hardware non-idealities for CiM-based DNN accelerators.

Existing frameworks for rapid DNN inference evaluation can be broadly classified into analytical and predictive approaches. Analytical frameworks such as RxNN \cite{9108292}, MNSIM \cite{7984877}, and CrossSim \cite{Xiao_2022}  model memory arrays (crossbars) assuming linearized device conductance. Hence, they do not capture the coupled effects of parasitic-induced voltage drops and voltage-dependent device nonlinearities. AIHWKit \cite{10.1063/5.0168089}, and Tile-Circuit \cite{luquin2025rapidaccuratetilecircuitdevice}, developed for PCM-based CiM, approximate IR drop using behavioral and Thevenin-equivalent models, respectively. X-Sim \cite{11539379}, exclusive to memristive arrays, employs fixed-point iterations that are not guaranteed to converge under strong device nonlinearities and severe IR drops. Although these frameworks report good agreement with SPICE, their validation is limited to a narrow range of design points at less advanced technology nodes, where parasitics are less severe. Hence, their robustness across broader design spaces, especially at advanced nodes, needs to be explored.

Predictive frameworks instead employ data-driven surrogate models. GENIEx \cite{9218688} trains a neural network on SPICE data to emulate crossbar behavior. However, it relies on labeled training data generated by computationally expensive SPICE simulations of memory arrays, which imposes substantial data-generation overhead and limits its suitability for rapid DSE.

To address these issues, the work in~\cite{11008637} introduces a rigorous framework that solves the physical CiM array equations in PyTorch using a self-consistent, iterative approach and integrates this approach with the inference simulations to obtain hardware-aware inference accuracy. Although highly accurate and much faster than traditional SPICE, this approach remains slow (due to its iterative construct) for DSE and is limited to simple DNN workloads or low-precision networks~\cite{11008637}.  

To close the gaps in existing approaches, we present \textit{PHASE}, a comprehensive framework that rapidly and accurately predicts end-to-end DNN inference accuracy for current-based CiM across a broad spectrum of memory technologies, array dimensions, interconnect parameters, and operating points, while preserving physical device, circuit, and interconnect effects. Our key contributions are as follows:

\begin{itemize}
    \item We propose \textit{PHASE}, a layout-aware crossbar model for current-based CiM, which comprises two components:
    \begin{itemize}
    \item \textit{SCOPE} (\textbf{S}ensitivity-based \textbf{C}losed-loop \textbf{O}perating \textbf{P}oint \textbf{E}valuator), a one-shot analytical construct that leverages crossbar array equations and device-current sensitivity to bias voltages to obtain the non-ideal crossbar currents.
    \item \textit{ROPE} (Data-free \textbf{R}educed-\textbf{O}rder \textbf{P}hysics-Informed Neural Network with Analytical R\textbf{e}construction for \textit{SCOPE} Initialization), a self-supervised neural network-based formulation that provides \textit{SCOPE} an initial estimate of operating points.
    \end{itemize}
    \item We carry out a comprehensive validation of \textit{PHASE} against the rigorous framework in ~\cite{11008637} across memory technologies, array sizes, interconnect parameters, and operating points, achieving an average inference accuracy gap of \textit{0.34}\% and $\sim$\textit{24.5}$\times$ runtime speedup over~\cite{11008637}.
    \item We demonstrate the capabilities of \textit{PHASE} for cross-layer design space exploration across SRAM-, RRAM-, and FeFET-based arrays, capturing contact sharing between memory cells in an array layout, interconnect parasitics, voltage-dependent device behavior, process variations, conductance drift, multilevel storage, and other important device-circuit attributes.
    \item We further demonstrate the accuracy and speed benefits of \textit{PHASE} through comparisons with alternative combinations of physics-informed neural network, analytical reconstruction, and \textit{SCOPE}-based modeling.
\end{itemize}

\section{Non-Ideal Crossbar Array Model}
\label{array_model}
\begin{figure*}[!t]
    \centering
    \subfloat[Layout-aware model of an $N \times M$ current-based CiM array depicting the parasitic resistances.\label{fig:array}]
    {\includegraphics[height=0.30\textheight,width=0.93\columnwidth,keepaspectratio]{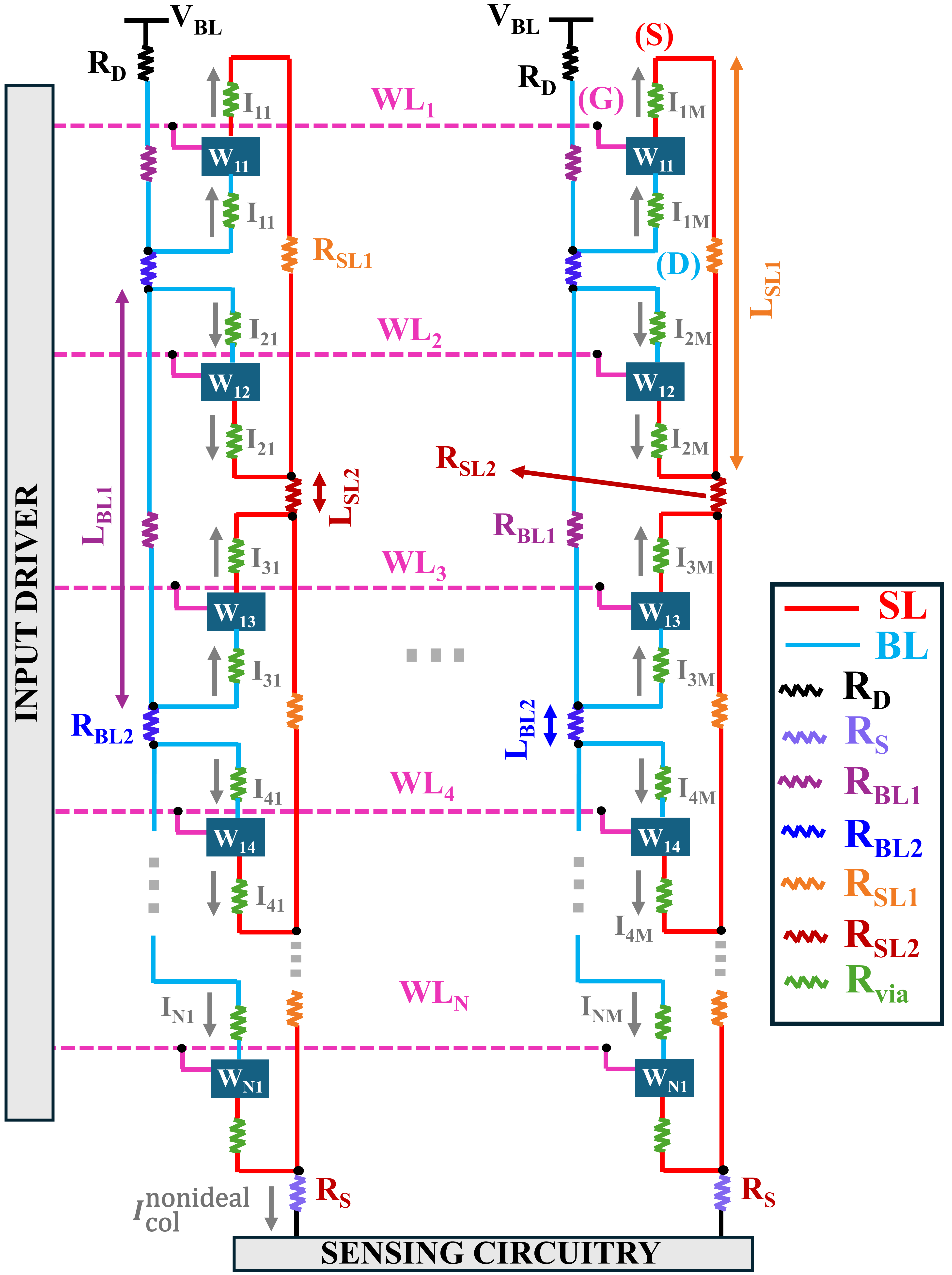}}
    \hspace{3mm}
    \subfloat[Schematics of (i) 8T-SRAM, (ii) 1T-1RRAM, and (iii) 1T-FeFET memory cells abstracted into a common three-terminal view, and (iv)--(vi) Layouts of a current-based CiM crossbar column employing the respective memory cells.\label{fig:memories}]
    {\includegraphics[width=1\columnwidth,keepaspectratio]{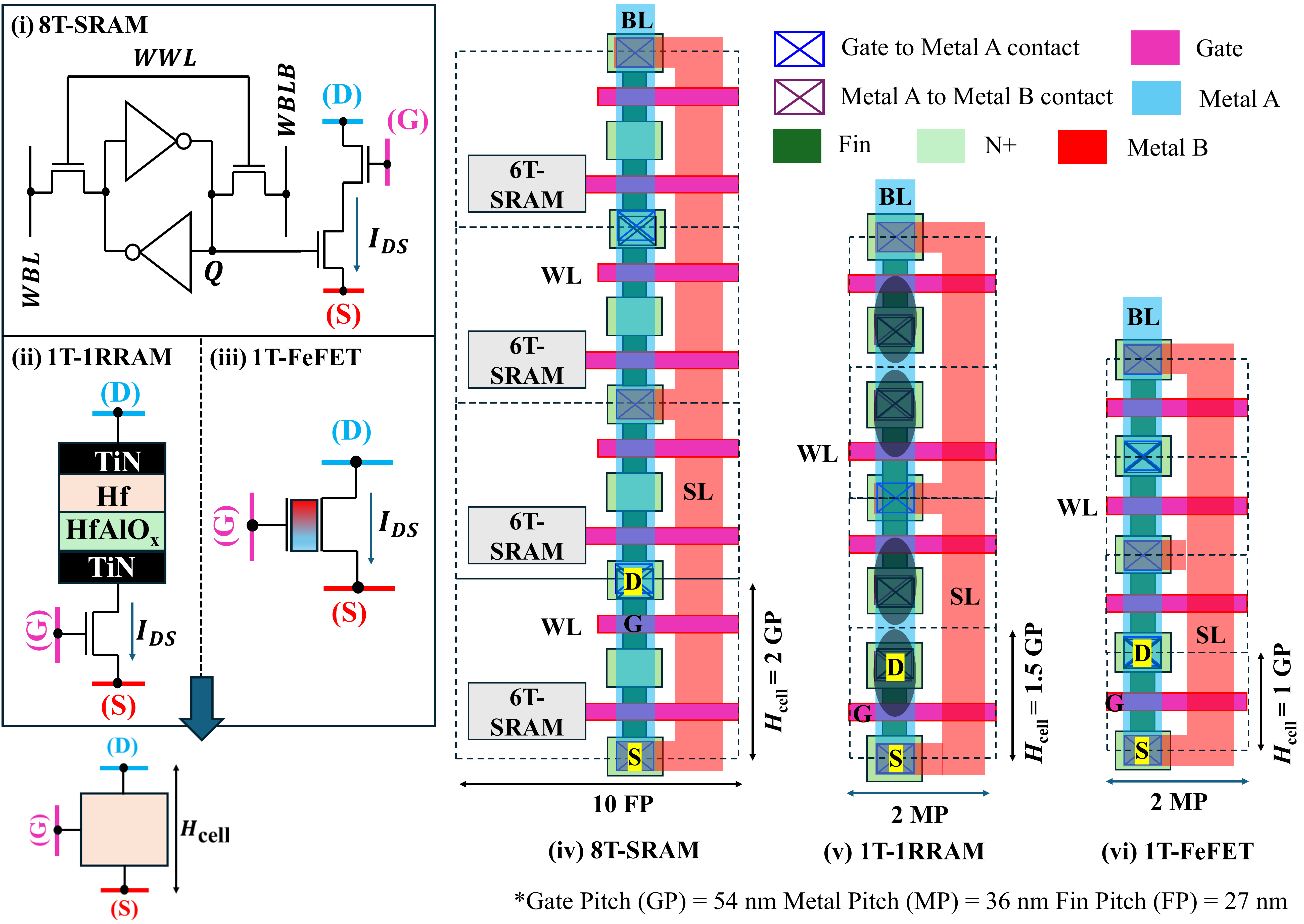}}
    \caption{Non-Ideal Crossbar Array Model: Schematic and Layout with 8T-SRAM, 1T-1RRAM, and 1T-FeFET as the memory cell.}
    \vspace{-3mm}
\end{figure*}

\subsection{Constituent Equations}
Fig.~\ref{fig:array} shows a generic $N \times M$ array comprising memory cells (storing weight bit-slices), input bit-streams applied to the word-lines (WL) running along the rows, and bit-lines (BL) and source-lines (SL) running along the columns. Fig.~\ref{fig:memories} (i)-(iii) models each memory cell as a three-terminal network with WL, BL, and SL connected to its G, D, and S terminals, respectively. Here, G denotes the gate of the access transistor (e.g., in 1T-1RRAM or the read port of 8T-SRAM) or the memory transistor (e.g., in 1T-FeFET). The D and S are the current-carrying terminals, with the stored weight bit-slice encoded by the conductance defined across them. In this work, we consider a G-input architecture in which input activations (\textit{A}) are applied to the G terminals, while the D and S terminals carry current along the columns. Alternatively, inputs may be applied to horizontally routed D terminals (with SL routed vertically) in a D-input architecture, such that the current-carrying terminals run orthogonally. We adopt the G-input architecture due to its greater robustness to non-idealities~\cite{https://doi.org/10.1002/aisy.202501046}.

Fig.~\ref{fig:array} also shows the parasitic resistances. $R_{S}$, $R_{D}$, $R_{BL1}$, $R_{BL2}$, $R_{SL1}$, $R_{SL2}$, and $R_{via}$ denote the sink (or sensing circuit) resistance, BL-driver resistance, wire resistance of BL and SL segments, and via resistance, respectively. To calculate the resistance of each wire segment, we account for contact sharing between the memory cells in an array layout, as shown in Fig.~\ref{fig:memories} (iv)-(vi). Consequently, the segment lengths (and hence resistances) depend on the memory-cell type, its layout height ($H_{\mathrm{cell}}$), and the number of shared contacts, while following the generalized periodic pattern of a memory column as illustrated in Fig.~\ref{fig:array}. The resulting segment lengths ($L_{BL1/2}, L_{SL1/2},$ -  Table~\ref{tab:wire_lengths}),
\begin{table}[t]
\centering
\caption{Memory-dependent interconnect lengths in 7-nm node}
\label{tab:wire_lengths}
\footnotesize
\renewcommand{\arraystretch}{0.9}
\setlength{\tabcolsep}{3pt}
\begin{tabular}{c|ccc}
\hline
& 8T-SRAM & 1T-1RRAM & 1T-FeFET \\
\hline
$H_{\mathrm{cell}}$ & 0.108 $\mu$m & 0.081 $\mu$m & 0.054 $\mu$m \\
$L_{BL1}$ & $2H_{\mathrm{cell}}$ & $1.33H_{\mathrm{cell}}$ & $2H_{\mathrm{cell}}$ \\
$L_{BL2}$ & $0$ & $0.67H_{\mathrm{cell}}$ & $0$ \\
$L_{SL1}$ & $2H_{\mathrm{cell}}$ & $2H_{\mathrm{cell}}$ & $2H_{\mathrm{cell}}$ \\
$L_{SL2}$ & $0$ & $0$ & $0$ \\
\hline
\end{tabular}
\vspace{-2mm}
\end{table}
yield the segment resistances as
\begin{equation}
    R_{BLj}=r_{BL}L_{BLj}, \quad R_{SLj}=r_{SL}L_{SLj}, \quad j\in\{1,2\},
\end{equation}
where $r_{BL}$ and $r_{SL}$ denote the BL and SL resistances per unit length, respectively. Since WLs drive the G terminals, their negligible current results in insignificant WL voltage drops; hence, each column can be analyzed independently.

Defining \(I_i\)  as the current through the cell in the \(i^{\mathrm{th}}\) row of a column, we express it as 
\begin{equation}
    I_i=G^{W_i}(V_{GS,i}\ ,V_{DS,i})\cdot V_{DS,i} 
\label{eq:gv}
\end{equation}
where $G^{W_i}$ is the conductance of the $i^{\mathrm{th}}$ cell, which is a function of its G-to-S voltage ($V_{GS,i}$), D-to-S voltage ($V_{DS,i}$), and the weight bit slice $W_i$ stored. For bit-slice = $b$, $W_i$ ranges from 0 to $2^b-1$. Similarly, for an input bit stream of $s$ bits, the WL / G-voltage applied to the $i^{\mathrm{th}}$ row, $V_{WL,i}/ V_{G,i}$, is one of the $2^s$ voltage levels between $0$ to $V_{DD}$. In this work, we consider the most common approach of using $s$ = 1, such that $V_{G,i} = V_{WL,i} \in \{0, V_{WL}\}$, where 0 and $V_{WL}$ encode the $i^{\mathrm{th}}$ activation bit ($A_i$) = 0 and 1, respectively.

For an ideal crossbar ($R_{S}=R_{D}=r_{BL}=r_{SL}=R_{via}=0$), $V_{D,i}$ = $V_{BL}$ (the applied BL voltage) and $V_{S,i}$ = $0$. Hence, the ideal cell current is given by
\begin{equation}
    I_i^{\mathrm{ideal}} = G^{W_i}(V_{WL,i}\ ,V_{BL})\cdot V_{BL} 
\end{equation}
However, in the presence of parasitic resistances, the D- and S-voltages of each cell are perturbed by IR drops. Applying KVL along BL and SL gives the D- and S-voltage of the $i^{\mathrm{th}}$ cell, respectively, as  
\begin{equation}
\begin{aligned}
V_{D,i} ={}& V_{BL}
-\left(R_D+\frac{R_{BL1}}{2}\right)\sum_{j=1}^{N}I_j
-R_{via}I_i \\
&-R_{BL2}\sum_{k=1}^{\left\lceil(i-1)/2\right\rceil}\sum_{j=2k}^{N}I_j
-R_{BL1}\sum_{k=1}^{\left\lfloor(i-1)/2\right\rfloor}\sum_{j=2k+1}^{N}I_j
\end{aligned}
\label{eq:vd}
\end{equation}
\begin{equation}
\begin{aligned}
V_{S,i} ={}& R_S\sum_{j=1}^{N}I_j + R_{via}I_i
+R_{SL1}\sum_{\substack{k=\left\lceil i/2\right\rceil\\k\ \mathrm{odd}}}^{N/2-1}
\sum_{j=1}^{2k}I_j\\
&+R_{SL2}\sum_{\substack{k=\left\lceil i/2\right\rceil\\k\ \mathrm{even}}}^{N/2-1}
\sum_{j=1}^{2k}I_j .
\end{aligned}
\label{eq:vs}
\end{equation}

Thus, from (\ref{eq:gv}), (\ref{eq:vd}) and (\ref{eq:vs}), the non-ideal cell current ($I_i$) and the non-ideal column current ($I_{\mathrm{col}}^{\mathrm{nonideal}}$) are obtained as 
\begin{equation}
    I_i=G^{W_i}(V_{WL,i}-V_{S,i}\ ,V_{D,i}-V_{S,i})\cdot (V_{D,i}-V_{S,i})
    \label{eq:gve}
\end{equation}
\begin{equation}
    I_{\mathrm{col}}^{\mathrm{nonideal}}=\sum_{i=1}^{N}I_i.
\end{equation}
Equations (\ref{eq:vd}), (\ref{eq:vs}) and (\ref{eq:gve}) are expressed in matrix form as
\begin{equation}
    \mathbf{V}_{D} = V_{BL}\mathbf{1}_N - \mathbf{R}_{D}\mathbf{I}
    \label{eq:vd_matrix}
\end{equation}
\begin{equation}
    \mathbf{V}_{S} = \mathbf{R}_{S}\mathbf{I}
    \label{eq:vs_matrix}
\end{equation}
\begin{equation}
    \mathbf{I} = \mathbf{G}_{MAT}(\mathbf{V}_{D}-\mathbf{V}_{S})
    \label{eq:i_matrix}
\end{equation}
\begin{equation}
    I_{\mathrm{col}}^{\mathrm{nonideal}}= \mathbf 1_N^T \mathbf I.
\end{equation}
Here,
$\mathbf{I}=[I_1\ I_2\ \cdots\ I_N]^T$,
$\mathbf{V}_D=[V_{D,1}\ V_{D,2}\ \cdots\ V_{D,N}]^T$,
$\mathbf{V}_S=[V_{S,1}\ V_{S,2}\ \cdots\ V_{S,N}]^T$, and  $\mathbf{G}_{MAT}$ is a square diagonal matrix of size $N \times N$ with its $i^{\mathrm{th}}$ diagonal element = $G^{W_i}(V_{WL,i}-V_{S,i}\ ,V_{D,i}-V_{S,i})$. $\mathbf{R}_{D}$ and $\mathbf{R}_{S}$ are square matrices of size $N \times N$  with entries
\begin{align}
[\mathbf R_D]_{i,j}={}&R_D+\frac{R_{BL1}}{2}
+R_{BL1}\min\!\left(
\left\lfloor\frac{i-1}{2}\right\rfloor,
\left\lfloor\frac{j-1}{2}\right\rfloor\right)
\notag\\
&+R_{BL2}\min\!\left(
\left\lceil\frac{i-1}{2}\right\rceil,
\left\lfloor\frac{j}{2}\right\rfloor\right)
+R_{via}\delta_{i,j}
\label{eq:rd_entry}
\end{align}
\begin{equation}
\begin{aligned}
[\mathbf R_S]_{i,j}={}&R_S+R_{via}\delta_{i,j}
+R_{SL1}\!\left(\left\lfloor\frac{N}{4}\right\rfloor
-\left\lfloor\frac{m_{ij}}{2}\right\rfloor\right)\\
&+R_{SL2}\!\left(\left\lfloor\frac{N/2-1}{2}\right\rfloor
-\left\lfloor\frac{m_{ij}-1}{2}\right\rfloor\right).
\end{aligned}
\label{eq:rs_entry}
\end{equation}
where $m_{ij}=\max(\lceil i/2\rceil,\lceil j/2\rceil)$ and \(\delta_{i,j}\) is Kronecker delta.

The coupled system of equations in (\ref{eq:vd_matrix})--(\ref{eq:i_matrix}) must be solved self-consistently  to obtain $I_{\mathrm{col}}^{\mathrm{nonideal}}$. Note, (\ref{eq:gve}) and (\ref{eq:i_matrix}) are dependent on the memory device and cell characteristics, and are, in general, nonlinear due to voltage-dependent conductance. 

Prior analytical modeling approaches either approximate the crossbar equations~\cite{10.1063/5.0168089, luquin2025rapidaccuratetilecircuitdevice} or ignore nonlinear, voltage-dependent memory cell conductance~\cite{7984877, 9108292}, both of which lead to substantial inaccuracies and limit their applicability to cases with less severe non-idealities. While predictive approaches capture non-idealities~\cite{9218688}, they rely on labeled data from expensive array simulations, and thereby do not facilitate efficient DSE. A recent model~\cite{11008637} rigorously solves (\ref{eq:vd_matrix})--(\ref{eq:i_matrix}) but requires iterations, making the evaluations slow and limited to low-precision DNNs.

In this work, our objective is to address the above limitations and propose a model, \textit{PHASE}, which (1) is based on coupled physical equations (\ref{eq:vd_matrix})--(\ref{eq:i_matrix}) (for high accuracy), (2) avoids iterations (for fast evaluation), (3) requires no labeled training data, (4) is amenable to DSE (i.e., does not need to be recalibrated if the range of a design knob is changed), and (5) is integrable into PyTorch-based DNN inference simulations.

\begin{table}[t]
    \centering
    \caption{Memory and Interconnect Model Parameters}
    \vspace{-1mm}
    \label{tab:device_parameters}
    \includegraphics[width=0.95\columnwidth]{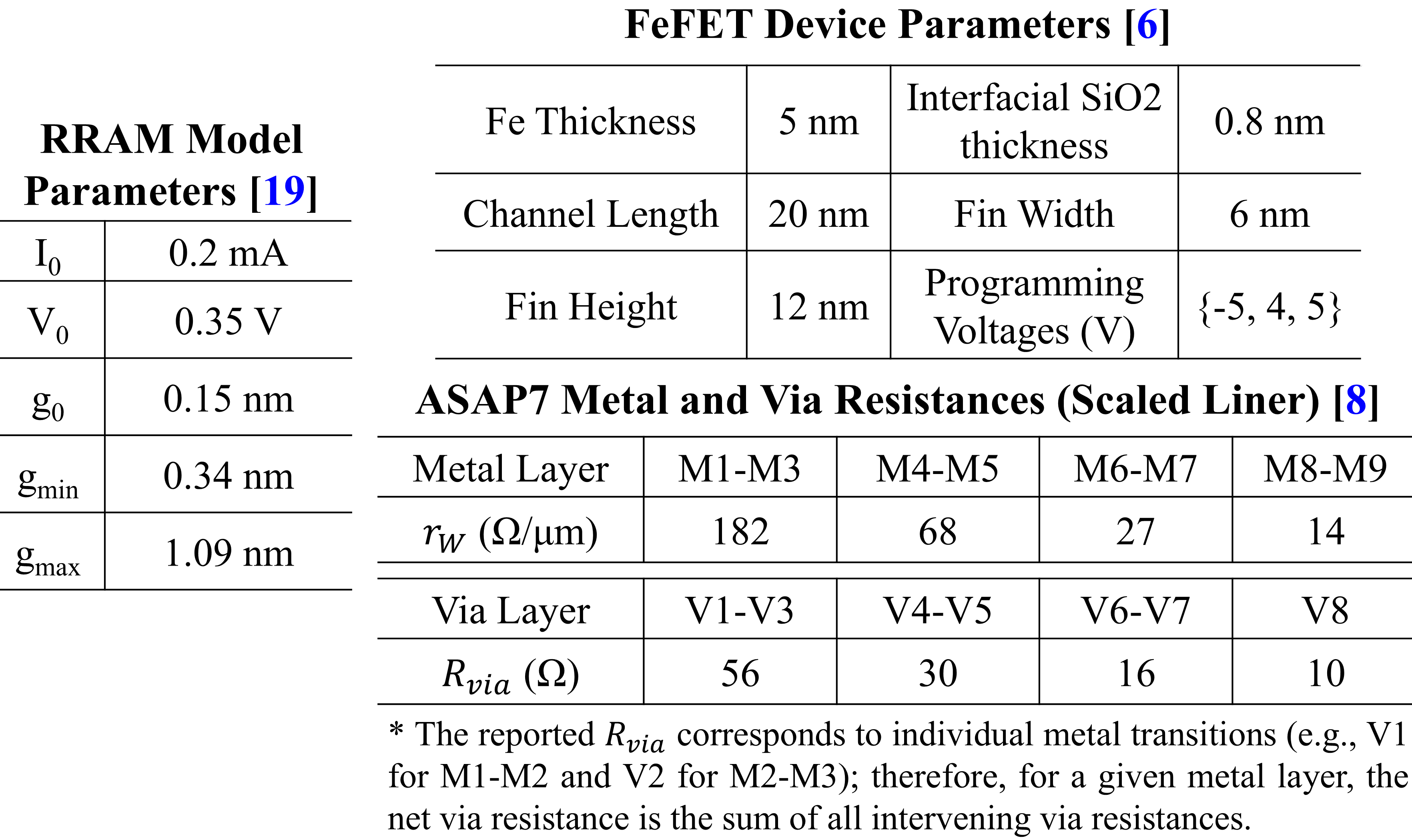}
    \vspace{-3mm}
\end{table}

\subsection{Simulation Details and Parameters}
Throughout this study, we analyze three memory technologies: 8T-SRAM, 1T-1RRAM (Al-doped HfO$_X$), and 1T-FeFET (based on hafnium zirconium oxide). The arrays are designed at the 7-nm node, with FinFETs modeled using the predictive technology models~\cite{6241523}. All FinFETs use a single fin to minimize cell area. Low-Standby-Power FinFETs are used in 8T-SRAM to minimize standby leakage, whereas High-Performance FinFETs are used in 1T-1RRAM and 1T-FeFET to reduce transistor resistance. The RRAM and FeFET models are obtained from~\cite{7448912} and~\cite{11202915}, respectively, and their model parameters are summarized in Table~\ref{tab:device_parameters}. The cell/array layouts in Fig.~\ref{fig:memories}(iv)--(vi) follow the design rules and gate/fin/metal pitch values of the ASAP7 PDK~\cite{CLARK2016105}. For interconnects, we use our prior model~\cite{9467160}, which captures surface and grain-boundary scattering in Cu interconnects with a Ta-scaled liner and TaN barrier; the resulting wire resistances per unit length ($r_W$) and via resistances are summarized in Table~\ref{tab:device_parameters}. We use $R_D=250\ \Omega$ and $R_S=0\ \Omega$ (considering an operational amplifier (OPAMP) in the sensing circuitry~\cite{8802267}), and, for simplicity, $r_{SL}=r_{BL}=r_W$. We consider bit-stream $s=1$ and bit-slice $b=1$ (or 1.58 for ternary FeFET). Note that \textit{PHASE} is not limited to these parameters and can be readily used for other designs as well. One MAC (multiply-and-accumulate) refers to evaluating a crossbar column for a single input and stored-weight configuration, equivalent to their dot product, with an ADC of quantization step $I_{\mathrm{quant}}$ digitizing $I_{\mathrm{col}}^{\mathrm{nonideal}}$ to produce the non-ideal MAC output. All inferences have been performed on NVIDIA H200 GPUs.

\section{Baseline Model}
\label{Baseline}
Before presenting \textit{PHASE}, we first develop and evaluate a baseline Multilayer Perceptron (MLP)-based non-ideal crossbar model (\textit{X--MLP}) to quantify its prediction accuracy and identify its limitations in generalizing across different values of a given set of design knobs. The MLP is chosen for its fast, non-iterative inference, and its accuracy is compared with the more rigorous (but slower) approach in~\cite{11008637}.

\subsection{X--MLP: Modeling Methodology} 
Since \textit{X--MLP} is closely related to GENIEx~\cite{9218688}, we adopt its formulation as a starting point, but appropriately modify it for the G-input design. Following GENIEx, we predict the per-cell non-ideality factor (\textit{NF}), defined for the $i^{\mathrm{th}}$ cell as
\begin{equation}
NF_i=\frac{I_i}{I_i^{\mathrm{ideal}}}.
\end{equation}
The corresponding \textit{NF} vector for a column is $\mathbf{NF}=[NF_1 \dots NF_N]^T$. However, unlike GENIEx, whose inputs consist solely of crossbar weights and activations, \textit{X--MLP} additionally incorporates design knobs to assess its suitability for DSE. Here, we consider $V_{BL}$ and $r_W$ as illustrative design knobs and examine whether \textit{X--MLP} can accurately predict the effect of these knobs on the non-ideal cell-current vector $\mathbf{I}$.

We model one column of an $N\times M$ crossbar using \textit{X--MLP}. Let $\mathbf A\in\{0,1\}^N$ and $\mathbf W \in \{0,\dots, 2^b - 1\}^N$ denote the binary activation and $b$-bit weight vectors in a crossbar column, respectively. \textit{X--MLP} consists of a $(2N+2)$-neuron input layer ($N$ each for the per-cell activations and weights, and one each for $V_{BL}$ and $r_W$), followed by a fully connected hidden layer with 500 neurons and an $N$-neuron output layer that predicts the \textit{NF} vector, $\mathbf{NF}^{\mathrm{MLP}}$. The MLP-predicted cell-current vector is obtained as $\mathbf I^{\mathrm{MLP}} =\mathbf{NF}^{\mathrm{MLP}}\odot\mathbf{I}^{\mathrm{ideal}}$, where $\odot$ denotes element-wise product and $\mathbf{I}^{\mathrm{ideal}}=[I_1^{\mathrm{ideal}}\ldots,I_N^{\mathrm{ideal}}]^T$ denotes the ideal cell current vector.
\vspace{-2mm}

\subsection{X--MLP: Crossbar-Level Accuracy}
\label{Baseline_ref}
As an example, we consider a $64\times 64$ 1T-1RRAM crossbar with $b = 1$ and a dummy column~\cite{10933557} (also modeled using \textit{X--MLP}). The current of the dummy column is subtracted from all other column currents to suppress false `1' currents caused by the high cell current ($I_{\mathrm{ON0}}$) when $W_i=0$ and $A_i=1$.

For training, we uniformly sample 15 $V_{BL}$ values over $0.15$--$0.65$ V, and 15 $r_W$ values over the range in Table~\ref{tab:device_parameters}, resulting in 225 $(V_{BL},r_W)$ design points. For each design point, \textit{X--MLP} is trained on 5000 $(\mathbf{A},\mathbf{W})$ pairs, with the corresponding SPICE-generated $\mathbf{NF}$ vectors serving as the training targets. $V_{WL}=0.45$ V, $R_{via} = 168\ \Omega$, and $I_{\mathrm{quant}}$ $= G^1(V_{WL},V_{BL})\cdot V_{BL} -\ G^0(V_{WL},V_{BL})\cdot V_{BL}$. \textit{X--MLP} achieves a mean square error (MSE) of $2.34\times10^{-4}$ on the training set.

Table~\ref{tab:X-MLP} summarizes the MAC prediction error of \textit{X--MLP} across different $(V_{BL}, r_W)$ design points. For each design point, the error is computed over 4,718,592 distinct $(\mathbf{A}, \mathbf{W})$ pairs by comparing their digitized crossbar outputs from \textit{X--MLP} with those obtained from~\cite{11008637}. The reported \% value denotes the fraction of $(\mathbf{A}, \mathbf{W})$ pairs producing erroneous outputs. Note, the $V_{BL}$ values used for evaluation are distinct from those used for training. Our observations are as follows:

\begin{enumerate}
    \item \textit{Limited prediction accuracy}: Although \textit{X--MLP} is $8.9\times$ faster than the framework in~\cite{11008637}, it suffers from large prediction errors despite having design knobs as inputs.
    \item \textit{Lack of physical consistency}: \textit{X--MLP} frequently predicts physically unrealizable operating points, such as negative S-voltages ($V_{S,i}<$ 0) and D-voltages exceeding the applied supply ($V_{D,i}>$ $V_{BL}$). Since the governing circuit equations are not enforced during training, learning the mapping over the large $(\mathbf{A},\mathbf{W})$ space for varying knob values is challenging. Consequently, the network fails to capture the interaction between voltage-dependent cell characteristics and interconnect-induced IR drops.
    \item \textit{Poor suitability for DSE}: Exploring different design knobs or operating ranges requires regenerating training data through computationally expensive SPICE simulations, making rapid DSE impractical.
\end{enumerate}
These observations motivate the need for a better non-ideal crossbar model that can more accurately handle varying design knobs without requiring labeled data.

\begin{table}[t]
\centering
\caption{MAC Prediction Error and Runtime of X--MLP compared to~\cite{11008637}}
\label{tab:X-MLP}
\begin{tabular}{c|cccc}
\multicolumn{5}{c}{\textbf{Accuracy Evaluation}} \\
\hline
$r_{W}~(\Omega)$ & 14 & 28 & 42 & 56 \\
\hline
$V_{BL}$ (V) & 0.20 & 0.25 & 0.35 & 0.45 \\
\hline
$|$\textit{X--MLP} - \cite{11008637}$|$ & 79.45\% & 86.64\% & 92.21\% & 95.92\% \\
\hline
\multicolumn{5}{c}{\textbf{Runtime* (in ms)}} \\
\hline
\textit{X--MLP} & \multicolumn{4}{c}{26.38} \\
\hline
\cite{11008637} & 233.146 & 233.005 & 232.945 & 236.788 \\
\hline
\end{tabular}

\vspace{1mm}
{\small * Runtime for 4,718,592 MAC operations}
\vspace{-2mm}
\end{table}

\section{The Proposed Crossbar Model - PHASE}
\label{PHASE}
Let us now present \textit{PHASE}, a Physics-based Analytical+Neural Model of Current-based CiM Arrays for Rapid DNN Accuracy Evaluation and Design Space Exploration. \textit{PHASE} has two components: (1) \textbf{S}ensitivity-based \textbf{C}losed-Loop \textbf{O}perating \textbf{P}oint \textbf{E}valuator (\textit{SCOPE}) (2) Data-Free \textbf{R}educed-\textbf{O}rder \textbf{P}hysics-Informed Neural Network with Analytical R\textbf{e}construction (\textit{ROPE}) for \textit{SCOPE} initialization. We describe each component in the following subsections.

\subsection{SCOPE: \textbf{S}ensitivity-based \textbf{C}losed-Loop \textbf{O}perating \textbf{P}oint \textbf{E}valuator}
\label{SCOPE}
\textit{SCOPE} is a one-shot, non-iterative analytical formulation derived from the governing circuit equations and memory cell characteristics to compute non-ideal crossbar currents. Beginning with an initial estimate of the crossbar operating point, \textit{SCOPE} uses cell current sensitivities to perturbations in its terminal voltages induced by interconnect resistances to compute the final operating point. As shown in Section~\ref{sec:scope}, the initial estimate need not be exact, since a closed-loop formulation (more details later) limits the impact of moderate initialization variations on \textit{SCOPE}'s solution.

In the absence of interconnect parasitics, the ideal terminal voltages of the cells in a crossbar column are
\begin{equation}
    \mathbf{V}_{G}^{\mathrm{ideal}} = V_{WL} \mathbf{A},\quad \mathbf{V}_{D}^{\mathrm{ideal}} = V_{BL}{\mathbf 1}_N, \quad   \mathbf{V}_{S}^{\mathrm{ideal}} = \mathbf{0}_N.
    \label{eq:change3}
\end{equation}
Here, $\mathbf{A}$ is the input vector of size $N$ with each entry $\in \{0,1\}$. 

In the presence of parasitics, the cell currents and S- and D-voltages deviate from their ideal values. To this end, \textit{SCOPE} evaluates the sensitivity of the $i^{\mathrm{th}}$ cell current to perturbations in $V_{GS,i}$ and $V_{DS,i}$, denoted by $G_{m,i}$ and $G_{ds,i}$, respectively:
\begin{equation}
    G_{m,i}\Big|_{V_{DS,i}} = \frac{\Delta I_i}{\Delta V_{GS,i}}\Big|_{V_{DS,i}}
\end{equation}
\begin{equation}
    G_{ds,i}\Big|_{V_{GS,i}} = \frac{\Delta I_i}{\Delta V_{DS,i}}\Big|_{V_{GS,i}}.
\end{equation}
The sensitivities of all the cells in a column are arranged in diagonal matrices
\begin{equation}
    \mathbf{G}_m = \mathrm{diag}( G_{m,1}, G_{m,2},\ldots, G_{m,N})
    \label{eq:gm}
\end{equation}
\begin{equation}
    \mathbf{G}_{ds} = \mathrm{diag}(G_{ds,1}, G_{ds,2},\ldots, G_{ds,N}).
    \label{eq:gds}
\end{equation}

Let the true operating point be $(\mathbf{I}, \mathbf{V}_S, \mathbf{V}_D)$. Thus, the deviation of the true cell-current vector from the ideal is
\begin{equation}
    \Delta\mathbf I = \mathbf I-\mathbf I^{\mathrm{ideal}}
    \label{eq:delI}
\end{equation}
and the corresponding effective bias-voltage shifts are
\begin{equation}
    \begin{aligned}
        \Delta\mathbf V_{GS} 
        &= \mathbf V_{S}^{\mathrm{ideal}}-\mathbf V_{S} = -\mathbf R_S\mathbf I
        \label{eq:delvs}
    \end{aligned}
\end{equation}
\begin{equation}
    \begin{aligned}
        \Delta\mathbf V_{DS}
        &= \big(\mathbf V_{D} - \mathbf V_{S}\big) -\big(\mathbf V_D^{\mathrm{ideal}} - \mathbf V_S^\mathrm{ideal}\big)\\
        &= -(\mathbf R_D + \mathbf R_S) \mathbf I
        \label{eq:delvd}
    \end{aligned}
\end{equation}
Using the sensitivity matrices in (\ref{eq:gm}) and (\ref{eq:gds}), the perturbation in current caused by these voltage deviations is estimated as
\begin{equation}
    \Delta\mathbf I \approx \mathbf{ G}_m \Delta\mathbf V_{GS} + \mathbf{ G}_{ds}\Delta\mathbf V_{DS}.
\end{equation}
Substituting the voltage shifts from (\ref{eq:delvs}) and (\ref{eq:delvd}) gives
\begin{equation}
    \Delta\mathbf I \approx -[\mathbf{G}_m\mathbf R_S + \mathbf{G}_{ds}(\mathbf R_D+\mathbf R_S)]\mathbf I.
    \label{eq:iB}
\end{equation}
We define the closed-loop feedback matrix
\begin{equation}
    \mathbf B = \mathbf{G}_m\mathbf R_S + \mathbf{G}_{ds}(\mathbf R_D+\mathbf R_S).
    \label{eq:B}
\end{equation}
Using (\ref{eq:delI}), (\ref{eq:iB}), and (\ref{eq:B}), the relation between the ideal and true current vector is therefore given by
\begin{equation}
    \mathbf I - \mathbf I^{\mathrm{ideal}} \approx -\mathbf B\mathbf I
    \label{eq:rram_rd1}
\end{equation}
\begin{equation}
    \implies \mathbf I \approx (\mathbf E_N+\mathbf B)^{-1}\mathbf I^{\mathrm{ideal}}
    \label{eq:this}
\end{equation}
where $\mathbf E_N$ is $N\times N$ identity matrix \big(invertibility of $(\mathbf E_N+\mathbf B)$ proven later\big). (\ref{eq:this}) gives the \textit{SCOPE}-approximated current
\begin{equation}
    \mathbf I^{\mathrm{SCP}} = (\mathbf E_N+\mathbf B)^{-1}\mathbf I^{\mathrm{ideal}}.
    \label{eq:rram_rd2}
\end{equation}
The corresponding S- and D-voltage estimates are $\mathbf{V}_S^{\mathrm{SCP}} = \mathbf{R}_S\mathbf{I}^{\mathrm{SCP}}$ and $\mathbf{V}_D^{\mathrm{SCP}} = V_{BL}\mathbf{1}_N - \mathbf{R}_D \mathbf{I}^{\mathrm{SCP}}$, respectively.

The matrix $\mathbf{B}$ captures the intrinsic negative feedback of the crossbar by describing how currents flowing through interconnects produce terminal-voltage deviations that reduce the effective bias voltages, thereby suppressing the cell currents.

Thus, central to \textit{SCOPE} is the current sensitivity computation. A straightforward approach is to compute the sensitivities at a single operating point. However, the voltage shifts induced by IR drop can be significant, and the cell current might exhibit strong nonlinearity with respect to both $V_{GS}$ and $V_{DS}$. Consequently, sensitivities based on a local tangent may not accurately capture the operating-point deviation from ideality.

\begin{figure}[t]
    \centering
    \includegraphics[width=0.34\textwidth, height=0.26\textheight]{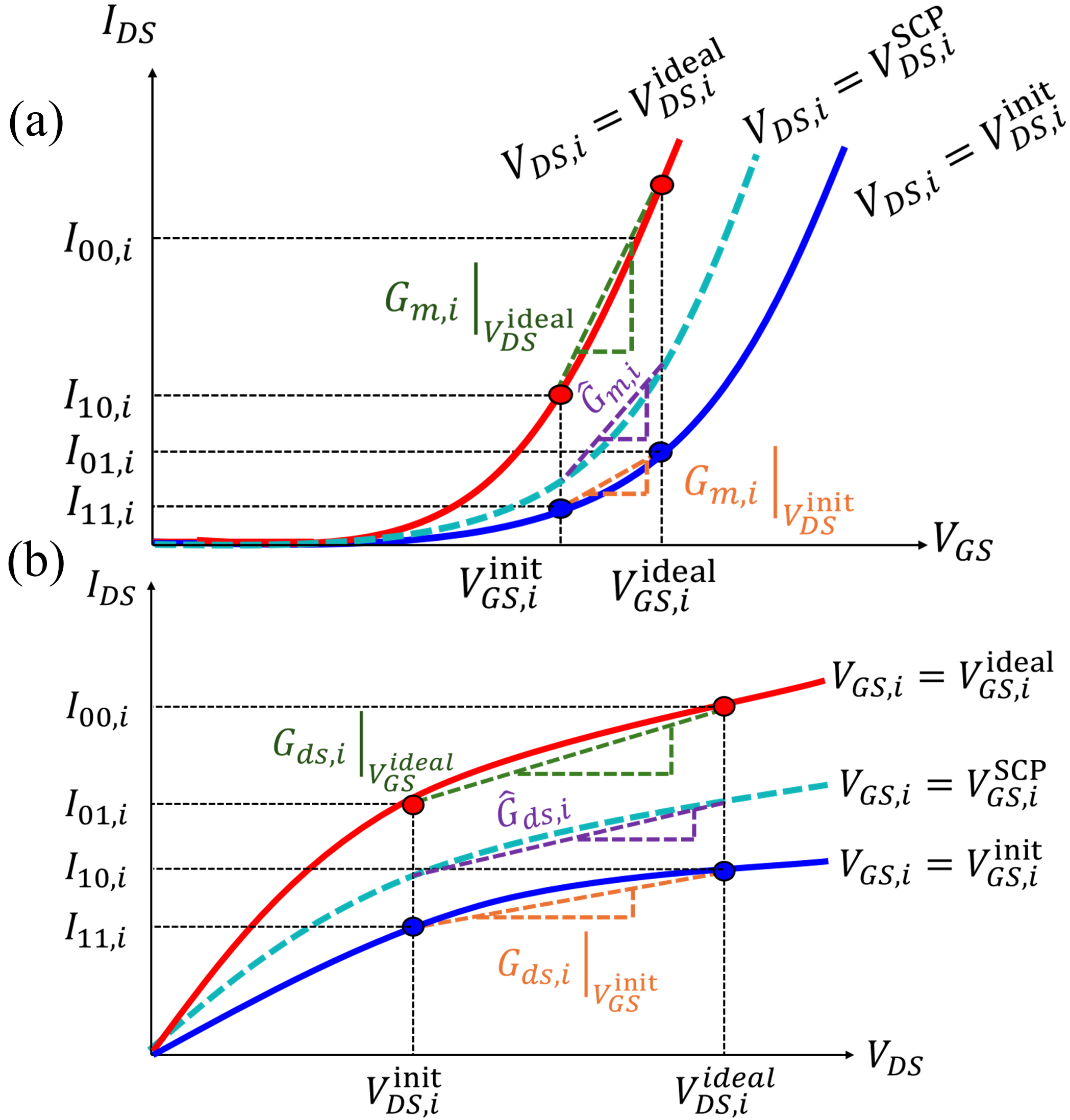}
    \vspace{-2mm}
    \caption{Graphical illustration of the computation of (a) $G_{m,i}$, (b) $G_{ds,i}$.}
    \label{fig:scope}
    \vspace{-3mm}
\end{figure}

To overcome this limitation, \textit{SCOPE} computes finite-interval (average) sensitivities over the region bounded by the ideal and an initialized operating point, as illustrated in Fig.~\ref{fig:scope}.

Let $\mathbf V_S^{\mathrm{init}}$ and $\mathbf V_D^{\mathrm{init}}$ denote vectors containing the initial estimate of the S- and D-voltages of each cell, respectively. (Note, the initialization process is discussed later in Section~\ref{PIANO}). Thus, the initial bias voltage shifts from ideality are
\begin{equation}
    \Delta \mathbf{V}_{GS}^{\mathrm{init}}=-\mathbf{V}_{S}^{\mathrm{init}},
\end{equation}
\begin{equation}
    \Delta \mathbf{V}_{DS}^{\mathrm{init}} = \mathbf{V}_{D}^{\mathrm{init}} - \mathbf{V}_{S}^{\mathrm{init}} - V_{BL}{\mathbf1}_N.
\end{equation}
These estimated voltage shifts define the region in which the true operating point is expected to lie. \textit{SCOPE} models the nonlinear dependence of cell current sensitivities on the terminal voltages over this considered region.
For each memory cell, four evaluations are performed:
\begin{align}
    I_{00,i} &= f^{W_i}(V_{GS,i}^{\mathrm{ideal}},V_{DS,i}^{\mathrm{ideal}}),
    \label{eq:lut1}\\
    I_{10,i} &= f^{W_i}(V_{GS,i}^{\mathrm{ideal}}+\Delta V_{GS,i}^{\mathrm{init}},V_{DS,i}^{\mathrm{ideal}}),\\
    I_{01,i} &= f^{W_i}(V_{GS,i}^{\mathrm{ideal}},V_{DS,i}^{\mathrm{ideal}}+\Delta V_{DS,i}^{\mathrm{init}}),\\
    I_{11,i} &= f^{W_i}(V_{GS,i}^{\mathrm{ideal}}+\Delta V_{GS,i}^{\mathrm{init}},
    V_{DS,i}^{\mathrm{ideal}}+\Delta V_{DS,i}^{\mathrm{init}}).
    \label{eq:lut2}
\end{align}
Here, $f^{W_i}(V_{GS, i}, V_{DS, i})$ denotes the function embodying the characteristics of a single cell corresponding to the weight state $W_i$, independent of the array parameters. For each programmable weight level, we sweep $V_{GS, i}$ and $V_{DS, i}$ in SPICE simulations of a single cell and store the corresponding current in a lookup table (LUT). The function $f^{W_i}(V_{GS, i}, V_{DS, i})$ is obtained by interpolating the LUT corresponding to weight $W_i$. Since the LUTs are generated at the cell level, their construction is a one-time and relatively inexpensive operation.

Let the average sensitivities of the $i^{\mathrm{th}}$ cell over the considered region be $\overline G_{m,i}$ and $\overline G_{ds,i}$. To compute $\overline G_{m,i}$, \textit{SCOPE} averages $G_{m,i}$ evaluated at the ideal and initialized values of $V_{DS,i}$. Accordingly,
\begin{equation}
    \begin{aligned}
    \overline G_{m,i} 
    & = \frac{1}{2}\Big[G_{m,i}\Big|_{V_{DS,i}^{\mathrm{ideal}}} +\ G_{m,i}\Big|_{(V_{DS,i}^{\mathrm{ideal}}+\Delta V_{DS,i}^{\mathrm{init}})}\Big]\\
    & = \frac{1}{2\Delta V_{GS,i}^{\mathrm{init}}}[(I_{10,i}-I_{00,i})+(I_{11,i}-I_{01,i})].
    \label{eq:change4}
    \end{aligned}
\end{equation}
Similarly, $\overline G_{ds,i}$ is computed by averaging the value of $G_{ds,i}$ at the ideal and initialized values of $V_{GS,i}$.
\begin{equation}
    \begin{aligned}
    \overline G_{ds,i} 
    & = \frac{1}{2}\Big[G_{ds,i}\Big|_{V_{GS,i}^{\mathrm{ideal}}} + G_{ds,i}\Big|_{V_{GS,i}^{\mathrm{ideal}}+\Delta V_{GS,i}^{\mathrm{init}}}\Big]\\
    & = \frac{1}{2\Delta V_{DS,i}^{\mathrm{init}}}[(I_{01,i}-I_{00,i}) + (I_{11,i}-I_{10,i})].
    \label{eq:change5}
    \end{aligned}
\end{equation}
Thus, the finite-interval sensitivity matrices and the resulting feedback matrix are
\begin{equation}
\begin{aligned}
\label{eq:new_B}
\overline{\mathbf G}_m &= \mathrm{diag}(\overline G_{m,1},\overline G_{m,2},\ldots,\overline G_{m,N}),\\
\overline{\mathbf G}_{ds} &= \mathrm{diag}(\overline G_{ds,1},\overline G_{ds,2},\ldots,\overline G_{ds,N}),\\
\mathbf B &= \overline{\mathbf G}_m\mathbf R_S+\overline{\mathbf G}_{ds}(\mathbf R_D+\mathbf R_S).
\end{aligned}
\end{equation}
Since $\overline G_{m,i}$ and $\overline G_{ds,i}$ represent finite-interval (secant-based) sensitivities rather than local small-signal derivatives, they provide greater robustness to \textit{SCOPE} under strong cell nonlinearities and severe IR drops.

A sufficient condition for the invertibility of $(\mathbf E_N+\mathbf B)$ \big(required for \eqref{eq:rram_rd2}\big) can be established using Gershgorin's circle theorem. If the infinite norm of $\mathbf B$, $\|\mathbf{B}\|_{\infty}$, satisfies
\begin{equation}
    \label{eq:bcond}
     \|\mathbf{B}\|_{\infty}= \max_i \sum_{j=1}^{N}|B_{ij}|<1,
\end{equation}
then all eigenvalues of $\mathbf B$ lie strictly inside the unit circle. Consequently, $-1$ cannot be an eigenvalue of $\mathbf B$, implying that $(\mathbf E_N+\mathbf B)$ is non-singular, and hence invertible.

\begin{figure}[t]
    \centering
    \includegraphics[width=0.32\textwidth, height=0.26\textheight]{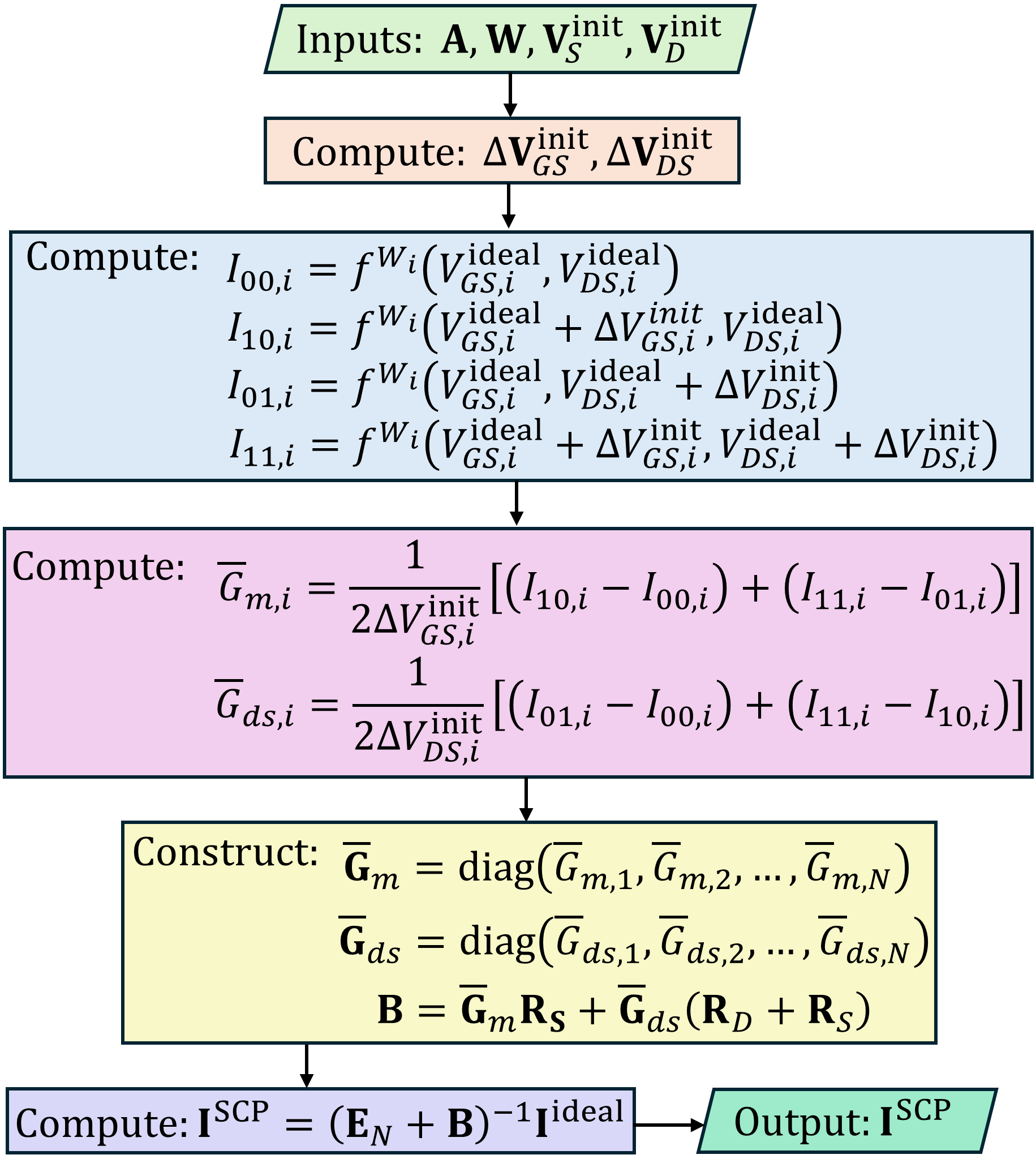}
    \vspace{-2mm}
    \caption{Algorithmic flowchart of \textit{SCOPE}}
    \label{fig:scope_algo}
    \vspace{-3mm}
\end{figure}

For the crossbars considered in this work (and for typical parameters in general), $\overline G_{m,i}$ and $\overline G_{ds,i}$ are of the order of $\mu\mathrm{S}$ for cells with $A_i=W_i=1$ and $\mathrm{pS}$ otherwise, while interconnect resistances are of the order of tens of $\Omega$ or less. Consequently, the entries $B_{ij}$ are at most of the order of $10^{-4}$, limiting the absolute row sums of $\mathbf B$ to at most the order of $10^{-2}$--$10^{-1}$. Thus,~(\ref{eq:bcond}) is satisfied and $(\mathbf E_N+\mathbf B)$ remains invertible over the considered operating range and crossbar dimensions. The \textit{SCOPE} algorithm is summarized in Fig.~\ref{fig:scope_algo}.
\vspace{-2pt}

\subsection{Impact of Initial Starting Point on SCOPE}
\label{sec:scope}
\begin{figure}[t]
    \centering
    \includegraphics[width=0.33\textwidth, height=0.26\textheight]{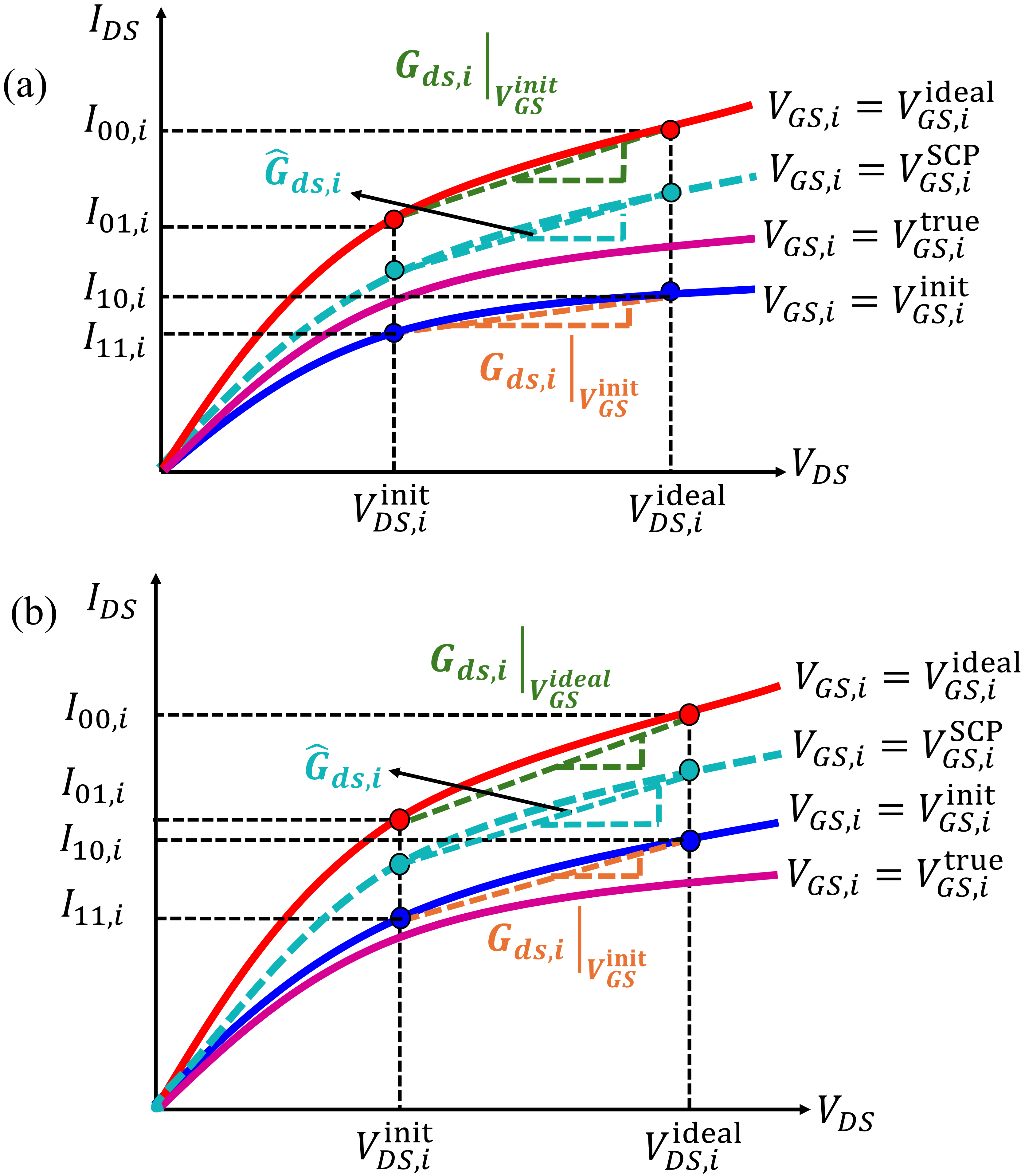}
    \caption{Geometric interpretation of \textit{SCOPE} initialization. (a) The estimate is driven toward the true operating point when the true characteristic lies between the ideal and initialized characteristics. (b) The estimate is pushed farther away when the true characteristic lies outside the initialization bounds.}
    \label{fig:scope_init}
    \vspace{-3mm}
\end{figure}

As illustrated in Fig.~\ref{fig:scope}, the $I_D$--$V_{DS}$ curve corresponding to $V_{GS,i}^{\mathrm{SCP}}$, whose secant slope is given by the average sensitivity $\overline{G}_{ds,i}$, lies between those corresponding to $V_{GS,i}^{\mathrm{ideal}}$ and $V_{GS,i}^{\mathrm{init}}$. An analogous argument applies to the $I_D$--$V_{GS}$ curve. Consequently, \textit{SCOPE} drives the estimate toward the true operating point only when the true device curves are enclosed by the ideal and initialized curves; otherwise, it pushes the estimate farther away from the true operating point, thereby increasing the error. The geometric interpretation is illustrated in Fig.~\ref{fig:scope_init}.

Assuming the initial operating point to be within the valid initialization regime, we next quantify the sensitivity of \textit{SCOPE}'s solution to the choice of initialization. Consider two initialization points within this regime, whose feedback matrices are $\mathbf B$ and $(\mathbf B+\Delta\mathbf B)$. The corresponding \textit{SCOPE} current estimates and their difference ($\Delta\mathbf I^{\mathrm{SCP}}$) are
\[
\hat{\mathbf I}^{\mathrm{SCP}}=(\mathbf E_N+\mathbf B+\Delta\mathbf B)^{-1}\mathbf I^{\mathrm{ideal}},
\quad
\mathbf I^{\mathrm{SCP}}=(\mathbf E_N+\mathbf B)^{-1}\mathbf I^{\mathrm{ideal}}
\]
\begin{equation}
\implies \mathbf I^{\mathrm{SCP}}
=(\mathbf E_N+\mathbf B)^{-1}(\mathbf E_N+\mathbf B+\Delta\mathbf B)\hat{\mathbf I}^{\mathrm{SCP}}
\end{equation}
\begin{align}
\Delta\mathbf I^{\mathrm{SCP}}
&=\hat{\mathbf I}^{\mathrm{SCP}}-\mathbf I^{\mathrm{SCP}}
\notag\\
&=\left[\mathbf E_N-(\mathbf E_N+\mathbf B)^{-1}
(\mathbf E_N+\mathbf B+\Delta\mathbf B)\right]\hat{\mathbf I}^{\mathrm{SCP}}
\notag\\
&=-(\mathbf E_N+\mathbf B)^{-1}\Delta\mathbf B\,
\hat{\mathbf I}^{\mathrm{SCP}}.
\label{eq:errorI}
\end{align}
Using the Neumann series for $(\mathbf E_N+\mathbf B)^{-1}$ gives
\begin{equation}
(\mathbf E_N+\mathbf B)^{-1}
=\mathbf E_N-\mathbf B+\mathbf B^2-\mathbf B^3+\cdots
\end{equation}
\[\implies
\|(\mathbf E_N+\mathbf B)^{-1}\|_\infty
\leq \|\mathbf E_N\|_\infty+\|\mathbf B\|_\infty
+\|\mathbf B^2\|_\infty+\cdots
\]
As established in Section~\ref{SCOPE}, $\|\mathbf B\|_\infty<1$ for the considered arrays and operating ranges, bounding the above series as
\begin{equation}
\|(\mathbf E_N+\mathbf B)^{-1}\|_\infty
\leq \frac{1}{1-\|\mathbf B\|_\infty}\approx 1.
\label{eq:inverse_norm_bound}
\end{equation}
Taking the infinity norm of (\ref{eq:errorI}) and using
(\ref{eq:inverse_norm_bound}) therefore gives
\begin{equation}
    \frac{\|\Delta\mathbf I^{\mathrm{SCP}}\|_{\infty}}
    {\|\hat{\mathbf I}^{\mathrm{SCP}}\|_{\infty}}
    \leq \frac{\|\Delta\mathbf B\|_{\infty}}{1-\|\mathbf B\|_{\infty}} = O(\|\Delta\mathbf B\|_{\infty}).
    \label{eq:init_sensitivity_bound}
\end{equation}
Thus, the closed-loop formulation of \textit{SCOPE} limits the relative variation in the estimated current to the same order as $\|\Delta \mathbf B\|_{\infty}$. Since $B_{ij}$ is at most of the order of $10^{-4}$, $\Delta B_{ij}$ is typically of the order of $10^{-5}$ or less. Consequently, $\|\Delta\mathbf B\|_\infty$ is of the order of $10^{-3}$--$10^{-2}$. Thus, as long as the initialization point lies within the valid initialization regime, its precise location has only a minor effect on \textit{SCOPE}'s current estimate.

\vspace{-3mm}
\subsection{X--PINN: Data-Free Physics-Informed Neural Network for SCOPE Initialization}
\label{pinn}
The limitations of \textit{X--MLP} in Section~\ref{Baseline_ref} motivate a fast, non-iterative, and physics-aware model that provides \textit{SCOPE} a suitable initial operating-point without relying on SPICE-generated labeled data. To this end, we explore \textit{X--PINN}, a Physics-Informed Neural Network that incorporates the governing crossbar equations and cell characteristics directly into its training objective. \textit{X--PINN is completely data-free and driven by physics-based loss function optimization.}

Similar to \textit{X--MLP}, we model one column of an $N\times M$ crossbar using \textit{X--PINN}. \textit{X--PINN} takes the activation and weight vectors $(\mathbf A,\mathbf W)$, along with design parameters of our choice, as inputs and predicts the \textit{NF} vector $\mathbf{NF}^{\mathrm{PINN}}$. The corresponding cell-current vector is reconstructed as $\mathbf I^{\mathrm{PINN}} =\mathbf{NF}^{\mathrm{PINN}}\odot\mathbf{I}^{\mathrm{ideal}}$. Using (\ref{eq:vd_matrix}) and (\ref{eq:vs_matrix}), the corresponding G-to-S and D-to-S voltage vectors are
\begin{equation}
    {\mathbf V}_{GS}^{\mathrm{PINN}} = V_{WL}\mathbf{A}-\mathbf{R}_{S}{\mathbf I^{\mathrm{PINN}}}
    \label{eq:pinn_start}
\end{equation}
\begin{equation}
   {\mathbf V}_{DS}^{\mathrm{PINN}} = V_{BL}\mathbf{1}_N - (\mathbf{R}_{D}+\mathbf{R}_{S}){\mathbf I^{\mathrm{PINN}}}
   \label{eq:spin}
\end{equation}
The cell-current vector evaluated at (${\mathbf V}_{GS}^{\mathrm{PINN}}$, ${\mathbf V}_{DS}^{\mathrm{PINN}}$) is 
\begin{equation}
\mathbf{I}^{\mathrm{LUT}} =
\begin{bmatrix}
f^{W_1}(V_{GS,1}^{\mathrm{PINN}},V_{DS,1}^{\mathrm{PINN}})\cdots
f^{W_N}(V_{GS,N}^{\mathrm{PINN}},V_{DS,N}^{\mathrm{PINN}})
\label{eq:modify}
\end{bmatrix}^{T}
\end{equation}
Rather than using multiple conditional statements to select the LUT corresponding to each cell's stored weight, we express the weight-dependent LUT evaluation in (\ref{eq:modify}) as a single algebraic expression using Lagrange basis polynomials:
\begin{equation}
\begin{aligned}
\mathbf{I}^{\mathrm{LUT}}
&=
\sum_{q=0}^{2^b-1}
\left[
\prod_{\substack{m=0\\m\neq q}}^{2^b-1}
\frac{\mathbf W-m\mathbf 1}{q-m}
\right]
\odot
f^{q}(\mathbf V_{GS}^{\mathrm{PINN}},
      \mathbf V_{DS}^{\mathrm{PINN}})\\
&=
\mathbf F^{\mathbf W}
(\mathbf V_{GS}^{\mathrm{PINN}},
 \mathbf V_{DS}^{\mathrm{PINN}}).
\end{aligned}
\label{eq:lut}
\end{equation}
Here, $\mathbf F^{\mathbf W}(\mathbf V_{GS},\mathbf V_{DS})$ denotes the function that evaluates the cell-current vector from the LUTs for a given weight vector $\mathbf W$ and terminal-voltage vectors $\mathbf V_{GS},\mathbf V_{DS}$. For a self-consistent solution, $\mathbf{I}^{\mathrm{PINN}}$ must match the LUT-based current vector in (\ref{eq:lut}). Accordingly, we define the physics residual as
\begin{equation}
    \mathbf R =  \mathbf{I}^{\mathrm{PINN}} - \mathbf{I}^{\mathrm{LUT}}.
\end{equation}
The \textit{X--PINN} network parameters are optimized by minimizing the root-mean-square (RMS) value of the physics residual:
\begin{equation}
    \mathcal{L}_{\mathrm{X-PINN}} = \frac{1}{\sqrt N}\|\mathbf{I}^{\mathrm{PINN}} - \mathbf{I}^{\mathrm{LUT}}\|_2
    \label{eq:pinn_end}
\end{equation}

Consequently, \textit{X--PINN} is trained by enforcing the governing crossbar equations and cell characteristics through the physics-based loss, without requiring SPICE-generated training data. This eliminates the data-generation overhead associated with the purely data-driven \textit{X--MLP}. The number and dimensions of hidden layers in \textit{X--PINN} depend on $N$ and the input design parameters.

The bias voltage vectors, (\ref{eq:pinn_start}) and (\ref{eq:spin}), obtained through \textit{X--PINN} are used to initialize \textit{SCOPE}. We refer to this combination of \textit{X--PINN} and \textit{SCOPE} as \textit{SPINN}. Although \textit{SPINN} is data-free and accurate (as shown later in Section~\ref{validation}), its runtime is dominated by the \textit{X--PINN} forward pass required for every MAC evaluation. To circumvent this repeated inference overhead while retaining the data-free nature of \textit{X--PINN}, we propose \textit{ROPE}, as described next.

\vspace{-3mm}
\subsection{ROPE: Data-Free \textbf{R}educed-\textbf{O}rder Physics-Informed Neural Network with Analytical R\textbf{e}construction for SCOPE Initialization}
\label{PIANO}
For any $(\mathbf{A}, \mathbf{W})$ pair, the \textit{ROPE} framework generates the S- and D-voltage profiles, $\mathbf{V}_S^{\mathrm{init}}$ and $\mathbf{V}_D^{\mathrm{init}}$, which serve as the initialization for \textit{SCOPE}. The implementation of \textit{ROPE} consists of the following steps:

\subsubsection{Dot Product (DP)-based Grouping}
For an $N\times M$ array, all $(\mathbf{A}, \mathbf{W})$ pairs can be grouped based on their dot product:
\[\mathcal{G}_{DP} = \{(\mathbf{A},\mathbf{W}) \mid \mathbf{A}\cdot\mathbf{W}=DP\}, DP\in\{0,\ldots,(2^b-1)N\}.\]
To avoid repeated \textit{X--PINN} inference for each $(\mathbf A,\mathbf W)$ pair, we identify a set of reference configurations for each $\mathcal{G}_{DP}$. Their current profiles are obtained once, and their corresponding voltage profiles are computed and stored. The voltage profiles of all other $(\mathbf A,\mathbf W)$ pairs within $\mathcal{G}_{DP}$ are reconstructed from these references at low computational cost.

\subsubsection{Identifying the Reference Configurations}
For each group $\mathcal{G}_{DP}$, we consider two reference configurations:
\begin{enumerate}[label=(\roman*)]
    \item \textit{TOP reference}: This reference is constructed to capture the maximum SL-side IR drop by concentrating the dot-product contribution in the fewest cells and placing them farthest from the sink. Specifically, for $DP>0$, with $L=2^b-1$ denoting the maximum weight, $K=\lceil DP/L\rceil$ gives the minimum number of activated cells required. These $K$ cells receive $A_i=1$, with the first $K-1$ assigned $W_i=L$ and the $K^{\mathrm{th}}$ cell assigned the residual weight $W_i=DP-(K-1)L$. The $K$ contributing cells are placed farthest from the sink, while all remaining cells are set to $(A_i,W_i)=(0,0)$.
    \begin{equation}
        \mathbf{A}_{\mathrm{TOP}}^{DP}=[\underbrace{1,\ldots,1}_{K},\underbrace{0,\ldots,0}_{N-K}]^{T},
    \end{equation}
    \begin{equation}
        \mathbf{W}_{\mathrm{TOP}}^{DP}=[\underbrace{L,\ldots,L}_{K-1},DP-(K-1)L,\underbrace{0,\ldots,0}_{N-K}]^{T}
        \label{ref_top}
    \end{equation}
    For $DP=0$, $\mathbf A_{\mathrm{TOP}}^{0}=\mathbf W_{\mathrm{TOP}}^{0}=\mathbf 0_N.$
    \item \textit{BOTTOM reference}: This reference is constructed to capture the maximum BL-side IR drop by activating all cells, such that cells not contributing to the dot product are in the $(A_i,W_i)=(1,0)$ state. The $K$ contributing cells retain the same weight assignment as in the \textit{TOP} reference but are placed closest to the sink. Thus,
    \begin{equation}
        \mathbf A_{\mathrm{BOT}}^{DP}=\mathbf 1_N,\quad
        \mathbf W_{\mathrm{BOT}}^{DP}
        =\operatorname{reverse}(\mathbf W_{\mathrm{TOP}}^{DP}).
        \label{ref_bottom}
    \end{equation}
\end{enumerate}
Note, $\mathbf A_{\mathrm{TOP}}^{DP}$ and $\mathbf A_{\mathrm{BOT}}^{DP}$ correspond to the minimum and maximum number of `ON' cells for a fixed $DP$, while placing the contributing weights at opposite spatial extremes.

\subsubsection{Training Modified \textit{X--PINN} for Reference Prediction}
To improve prediction accuracy, we train two separate \textit{X--PINN} networks with a modified input architecture to predict the \textit{NF} vectors of the \textit{TOP} and \textit{BOTTOM} references, $\mathbf{NF}_{\mathrm{TOP}}^{DP}$ and $\mathbf{NF}_{\mathrm{BOT}}^{DP}$. Since $\mathbf A_{\mathrm{TOP}}^{DP}$ is uniquely determined from $\mathbf W_{\mathrm{TOP}}^{DP}$, while $\mathbf A_{\mathrm{BOT}}^{DP}=\mathbf 1_N$, the activation vectors need not be explicitly provided as inputs for either network. Thus, each network takes only the corresponding $N$-dimensional reference weight vector and the selected design knobs as inputs. We denote the resulting networks as $\textit{X--PINN}_{\mathrm{TOP}}$ and $\textit{X--PINN}_{\mathrm{BOT}}$, respectively. The predicted \textit{NF} vectors yield the reference current and voltage profiles as
\begin{equation}
\mathbf I_{\mathrm{TOP/BOT}}^{DP}
=\mathbf{NF}_{\mathrm{TOP/BOT}}^{DP}\odot
\mathbf I_{\mathrm{TOP/BOT}}^{\mathrm{ideal},DP},
\end{equation}
\begin{equation}
\begin{aligned}
\mathbf V_{S,\mathrm{TOP/BOT}}^{DP}
&=\mathbf R_S\mathbf I_{\mathrm{TOP/BOT}}^{DP},\\
\mathbf V_{D,\mathrm{TOP/BOT}}^{DP}
&=V_{BL}\mathbf 1_N-\mathbf R_D\mathbf I_{\mathrm{TOP/BOT}}^{DP}.
\end{aligned}
\end{equation}
Thus, unlike \textit{X--PINN}, \textit{X--PINN}${_\mathrm{TOP}}$ and \textit{X--PINN}${_\mathrm{BOT}}$ have $N$ fewer inputs due to the exclusion of $\mathbf A$ and only need to learn the reference configurations rather than all possible $(\mathbf A,\mathbf W)$ pairs. Their reduced learning and input spaces therefore require fewer and/or smaller hidden layers than \textit{X--PINN} for the same $N$ and input design parameters, resulting in smaller network sizes (hence, \textit{reduced-order models}) and lower inference costs.
 
\subsubsection{Analytical Reconstruction of Non-Reference Configurations}
\begin{figure}[t]
    \centering
    \includegraphics[width=0.41\textwidth, height=0.32\textheight]{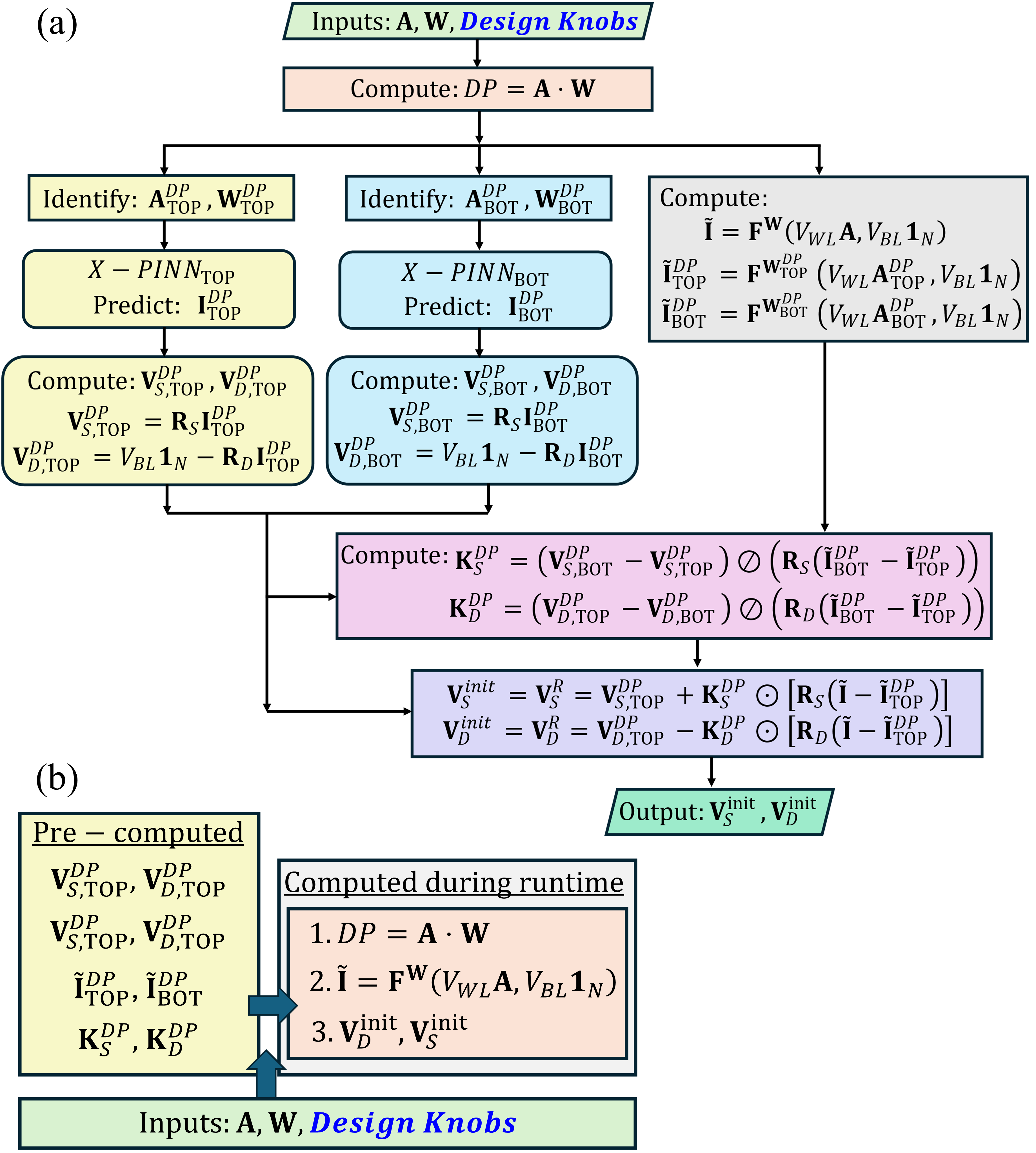}
    \vspace{-1mm}
    \caption{Overview of \textit{ROPE}: (a) \textit{ROPE} algorithm to obtain the \textit{SCOPE} initialization voltages $\mathbf{V}_S^{\mathrm{init}}$ and $\mathbf{V}_D^{\mathrm{init}}$, and (b) runtime-optimized inference flow of \textit{ROPE} using precomputed reference vectors and correction coefficients.}
    \vspace{-2mm}
    \label{fig:rope}
\end{figure}

Using the voltage profiles of the \textit{TOP} and \textit{BOTTOM} references, we approximately reconstruct the voltage profiles of any $(\mathbf A,\mathbf W)\in\mathcal G_{DP}$ relative to these references as
\begin{equation}
    \mathbf V_S^{\mathrm{R}} = \mathbf V_{S,\mathrm{TOP}}^{DP} + \mathbf K_S^{DP}\odot\left[\mathbf R_S\left(\tilde{\mathbf I}-\tilde{\mathbf I}_{\mathrm{TOP}}^{DP}\right)\right],
    \label{eq:piano1}
\end{equation}
\begin{equation}
    \mathbf V_D^{\mathrm{R}} = \mathbf V_{D,\mathrm{TOP}}^{DP} - \mathbf K_D^{DP}\odot \left[\mathbf R_D\left(\tilde{\mathbf I}-\tilde{\mathbf I}_{\mathrm{TOP}}^{DP}\right)\right].
    \label{eq:piano2}
\end{equation}
$\tilde{\mathbf I}$, $\tilde{\mathbf I}_{\mathrm{TOP}}^{DP}$, and $\tilde{\mathbf I}_{\mathrm{BOT}}^{DP}$ denote the ideal cell-current profiles of the target, \textit{TOP}, and \textit{BOTTOM} configurations, respectively.
\begin{equation}
    \tilde{\mathbf I} = \mathbf{F}^{\mathbf{W}}(V_{WL}\mathbf A,V_{BL}\mathbf 1_N),
    \label{eq:change1}
\end{equation}
\begin{equation}
    \tilde{\mathbf I}_{\mathrm{TOP}}^{DP} = \mathbf{F}^{\mathbf{W}_{\mathrm{TOP}}^{DP}}(V_{WL}\mathbf A_{\mathrm{TOP}}^{DP},V_{BL}\mathbf 1_N).
    \label{eq:change2}
\end{equation}
\begin{equation}
    \tilde{\mathbf I}_{\mathrm{BOT}}^{DP} = \mathbf{F}^{\mathbf{W}_{\mathrm{BOT}}^{DP}}(V_{WL}\mathbf A_{\mathrm{BOT}}^{DP},V_{BL}\mathbf 1_N)
    \label{eq:i_bot}
\end{equation}
The correction coefficients $\mathbf K_S^{DP}$ and $\mathbf K_D^{DP}$ calibrate the reconstruction for arbitrary configurations in $\mathcal G_{DP}$ using the \textit{TOP} and \textit{BOTTOM} references as anchors:
\begin{equation}
\hspace{-5mm}
\mathbf K_S^{DP}
=(\mathbf V_{S,\mathrm{BOT}}^{DP}-\mathbf V_{S,\mathrm{TOP}}^{DP})
\oslash
[\mathbf R_S(\tilde{\mathbf I}_{\mathrm{BOT}}^{DP}-\tilde{\mathbf I}_{\mathrm{TOP}}^{DP})],
\label{eq:ks}
\end{equation}
\begin{equation}
\hspace{-3mm}
\mathbf K_D^{DP}
=(\mathbf V_{D,\mathrm{TOP}}^{DP}-\mathbf V_{D,\mathrm{BOT}}^{DP})
\oslash
[\mathbf R_D(\tilde{\mathbf I}_{\mathrm{BOT}}^{DP}-\tilde{\mathbf I}_{\mathrm{TOP}}^{DP})].
\label{eq:kd}
\end{equation}
where $\oslash$ denotes element-wise division. At the maximum dot product, $DP_{\max}=(2^b-1)N$, the \textit{TOP} and \textit{BOTTOM} configurations coincide, yielding $\tilde{\mathbf I}_{\mathrm{TOP}}^{DP_{\max}}=\tilde{\mathbf I}_{\mathrm{BOT}}^{DP_{\max}}$; hence, we set $\mathbf K_S^{DP_{\max}}=\mathbf K_D^{DP_{\max}}=\mathbf 1_N$. The reconstructed profiles are used to initialize \textit{SCOPE}, i.e., $\mathbf V_S^{\mathrm{init}}=\mathbf V_S^{\mathrm{R}}$ and $\mathbf V_D^{\mathrm{init}}=\mathbf V_D^{\mathrm{R}}$. Fig.~\ref{fig:rope}(a) summarizes the \textit{ROPE} algorithm.

\vspace{+2mm}
\subsubsection{Runtime Optimization of ROPE}
\label{phase_runtime}
Fig.~\ref{fig:rope}(b) summarizes the runtime optimization flow of \textit{ROPE}. For a given design point, S- and D-voltages of the \textit{TOP} and \textit{BOTTOM} references, $\mathbf{V}_{S,\mathrm{TOP}}^{DP}$, $\mathbf{V}_{D,\mathrm{TOP}}^{DP}$, $\mathbf{V}_{S,\mathrm{BOT}}^{DP}$, and $\mathbf{V}_{D,\mathrm{BOT}}^{DP}$, with the correction coefficients $\mathbf{K}_S^{DP}$ and $\mathbf{K}_D^{DP}$, are precomputed and stored.

During inference, each $(\mathbf A,\mathbf W)$ pair is first assigned its corresponding $\mathcal{G}_{DP}$, following which the precomputed vectors are retrieved to reconstruct the S- and D-voltage profiles. The reconstructed voltages are then supplied to \textit{SCOPE} to compute the non-ideal column currents. Thus, the resulting online flow involves only precomputed vector retrieval, batched matrix multiplication, LUT evaluation, and element-wise operations, all efficiently fused into GPU-friendly kernels. Together, \textit{ROPE} and \textit{SCOPE} constitute the \textit{PHASE} framework.

\vspace{-2mm}
\section{Validation}
\label{validation}
In this section, we evaluate \textit{PHASE} against the rigorous framework of~\cite{11008637} across memory technologies, interconnect resistances, array dimensions, and operating points at (1) the crossbar level to assess their MAC prediction accuracy and computational efficiency and (2) the system level in terms of DNN inference accuracy and simulation speedup. We also compare \textit{PHASE} with \textit{SPINN} at the crossbar level. All MAC errors are evaluated using the same test vectors as \textit{X--MLP}.

For hardware-aware DNN inference, convolutions are mapped to batched multiplications between input and weight matrices of dimensions $(B,U,V)$ and $(V,T)$, respectively, and evaluated using \textit{PHASE}, \textit{SPINN}, or the model in~\cite{11008637}. For $P_W$-bit weights, the weights are mapped onto $P_W\lceil V/N\rceil\lceil T/N\rceil$ $N\times N$ arrays in $P_W$ parallel planes, with input vectors partitioned into $N$-element row segments and broadcast across the $T$-dimension and all planes. Unless mentioned, weights and activations are quantized to 4 bits. $I_{\mathrm{quant}}=f^1(V_{WL},V_{BL})$ for 8T-SRAM and 1T-FeFET, whereas $(f^1(V_{WL},V_{BL})-f^0(V_{WL},V_{BL}))$ for 1T-1RRAM with a dummy column.

\vspace{-3mm}
\subsection{\texorpdfstring{$64\times64$ 1T-1RRAM crossbar with varying $V_{BL}$ and $r_{W}$}
{64x64 1T-1RRAM Crossbar}}
\label{phase_base}
For the same baseline study as in Section~\ref{Baseline_ref}, \textit{SPINN} and \textit{PHASE} setups are detailed below:
\begin{enumerate}[label=(\roman*)]
    \item \textit{SPINN}: \textit{X--PINN} within \textit{SPINN} employs a fully connected hidden layer with 500 neurons. It is trained over 2500 $(V_{BL},r_W)$ design points, obtained by uniformly sampling 50 values each of $V_{BL}$ over $0.15$--$0.65$ V and $r_W$ over the range in Table~\ref{tab:device_parameters}. At each design point, we use the same 5000 $(\mathbf A,\mathbf W)$ training pairs as in \textit{X--MLP}. The predicted $\mathbf{NF}^{\mathrm{PINN}}$ is used to obtain the \textit{SCOPE} initializations, $\mathbf V_S^{\mathrm{init}}$ and $\mathbf V_D^{\mathrm{init}}$.
    \item \textit{PHASE}: \textit{X--PINN}$_{\mathrm{TOP}}$ and \textit{X--PINN}$_{\mathrm{BOT}}$ each employ 64+2 input neurons (one each for $V_{BL}$ and $r_W$) and a fully connected hidden layer with 300 neurons. Both are trained on the same 2500 $(V_{BL}, r_W)$ pairs as above.
\end{enumerate}
$V_{WL}=0.45$ V and $R_{via}=168~\Omega$. Table~\ref{tab:rram_baseline} summarizes the MAC prediction errors of \textit{PHASE} and \textit{SPINN} with respect to~\cite{11008637}, along with the DNN inference accuracy and speedup of \textit{PHASE} over~\cite{11008637}. We make the following observations:
\begin{enumerate}
    \item \textit{SPINN} maintains a MAC prediction error below $1.15\%$, increasing from $0.10\%$ at $(V_{BL},r_W)=(0.15~\mathrm{V},14~\Omega)$ to only $1.14\%$ at $(0.70~\mathrm{V},243~\Omega)$. While stronger non-idealities make the physics-based loss in \textit{X--PINN} more challenging to optimize (leading to mild inaccuracies in \textit{SCOPE} initialization), the initialization robustness of \textit{SCOPE}, established in Section~\ref{sec:scope}, limits the resulting impact on the computed current.
    \item For MAC prediction, \textit{PHASE} outperforms \textit{SPINN} at lower IR drops, with errors of $0.01\%$ and $0.11\%$, respectively, at $(0.25~\mathrm{V},28~\Omega)$. At higher IR drops, \textit{PHASE} is \textit{slightly} less accurate, yielding $3.51\%$ error compared to \textit{SPINN}'s $1.14\%$ at $(0.70~\mathrm{V},243~\Omega)$. As $r_W$ and IR drops increase, the approximations in (\ref{eq:piano1}) and (\ref{eq:piano2}), along with the larger entries in $\mathbf{R_S}$ and $\mathbf{R_D}$, introduce mild errors in \textit{ROPE}-reconstructed voltage profiles. However, \textit{SCOPE} is robust to these deviations, limiting their effect on the final computation.
    \item Compared with \textit{X--MLP}'s $79.45$--$95.92\%$ MAC prediction error, \textit{PHASE} keeps the error below $3.51\%$ across the evaluated design points \textit{without labeled training data}.
    \item Owing to their physics-informed formulation, both \textit{SPINN} and \textit{PHASE} maintain high MAC prediction accuracy even for parameter values beyond their respective training ranges, e.g., $(V_{BL},r_W)=(0.70~\mathrm{V},243~\Omega)$.
    \item At the DNN level, \textit{PHASE} predicts accuracy within 0.33\% of~\cite{11008637} for VGG-9 and 0.31\% for ResNet-50.
    \item \textit{PHASE} evaluates the test set in $\sim14.86$ ms, achieving a $\sim2.05\times$ speedup over \textit{SPINN} ($\sim30.47$ ms), validating the runtime optimization proposed in Section~\ref{phase_runtime}.
    \item \textit{PHASE} provides an average inference speedup of $20.36\times$ for VGG-9 on CIFAR-10 and $20.61\times$ for ResNet-50 on CIFAR-100 over~\cite{11008637}. Speedup increases with the severity of non-ideality as~\cite{11008637} requires more iterations to converge, while the runtime of \textit{PHASE} remains fairly constant.
\end{enumerate}

\vspace{-4mm}
\subsection{\texorpdfstring{$64\times64$ 8T-SRAM Crossbar: Impact of $r_W$ and $R_{via}$}
{64x64 8T-SRAM Crossbar: Impact of rW and Rvia}}
\label{sram_64}
For both \textit{SPINN} and \textit{PHASE}, the network architectures remain the same as in Section~\ref{phase_base}, with $r_W$ and $R_{via}$ as the two design-knob inputs. \textit{X--PINN} in \textit{SPINN} is trained using the same $(\mathbf A,\mathbf W)$ pairs as before. All networks are trained over 2500 $(r_W, R_{via})$ design points, obtained by uniformly sampling 50 values of each parameter over their ranges in Table~\ref{tab:device_parameters}. $V_{WL}=0.45$ V and $V_{BL}=0.25$ V. Table~\ref{tab:sram_64} summarizes the results for different values of $r_W$ and $R_{via}$.
\begin{enumerate}
    \item We observe that $R_{via}$ does not contribute much to non-idealities (since it is much smaller than the cell resistance). In contrast, $r_W$, due to the distributed resistance of interconnects, profoundly impacts inference accuracy.
    \item Both \textit{SPINN} and \textit{PHASE} achieve MAC prediction errors below $0.5\%$ for $r_W=14$--$68~\Omega$. Even at $r_W=243~\Omega$, the errors remain limited to $2.60\%$ and $2.73\%$, respectively. The mild increase in error with stronger non-idealities and the slightly higher error of \textit{PHASE} over \textit{SPINN} are attributed to the factors discussed in Section~\ref{phase_base}.
    \item At the DNN level, \textit{PHASE} predicts accuracy within 0.17\% of~\cite{11008637} for ResNet-18 and 0.23\% for VGG-9.
    \item \textit{PHASE} evaluates the test set in $\sim13.16$ ms, achieving a $2.17\times$ speedup over \textit{SPINN} ($\sim28.57$ ms). The slightly lower runtimes as compared to the 1T-1RRAM case is attributed to the absence of dummy columns.
    \item \textit{PHASE} provides average speedups of $27.13\times$ and $23.67\times$ over~\cite{11008637} for ResNet-18 and VGG-9, respectively.
\end{enumerate}

\begin{table*}[t]
\centering
\textbf{MAC Prediction Error, DNN Inference Accuracy, and Speedup Evaluation}

\vspace{0mm}

\begin{minipage}{0.32\textwidth}
\centering
\caption{$64\times64$ 1T-1RRAM Crossbar}
\label{tab:rram_baseline}
\includegraphics[width=\linewidth]{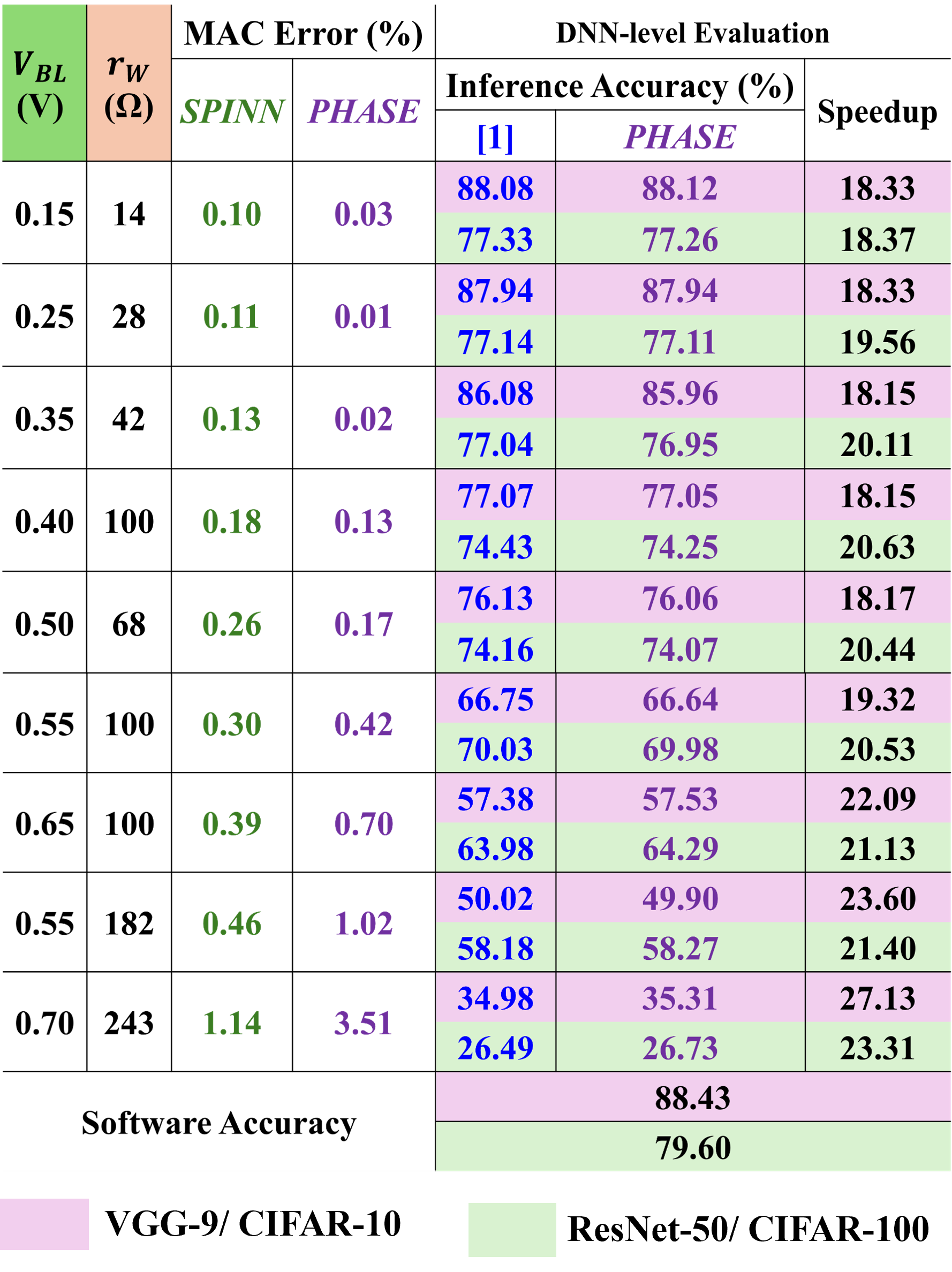}
\end{minipage}
\hfill
\begin{minipage}{0.32\textwidth}
\centering
\caption{$64\times64$ 8T-SRAM Crossbar}
\label{tab:sram_64}
\includegraphics[width=\linewidth]{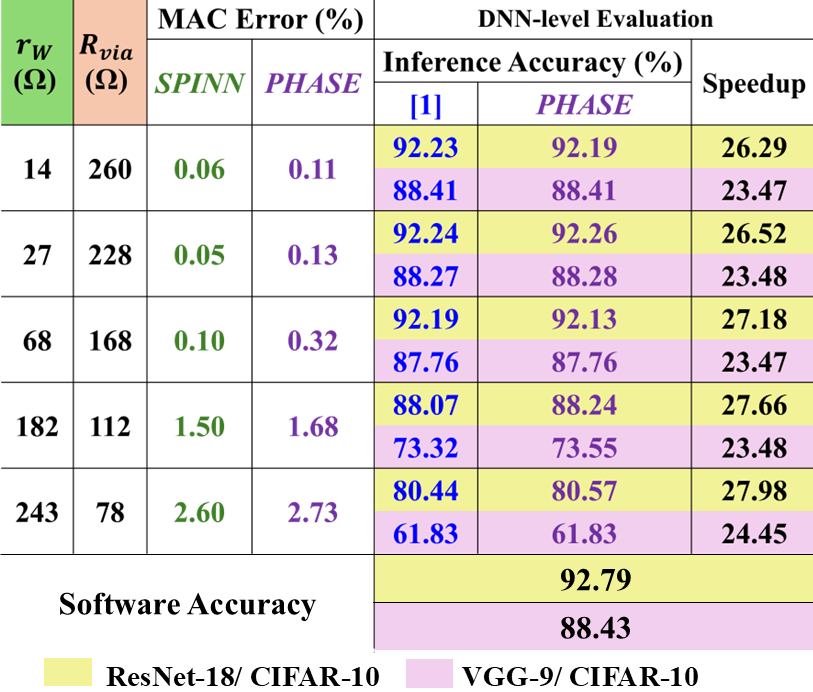}
\end{minipage}
\hfill
\begin{minipage}{0.32\textwidth}
\centering
\caption{$128\times128$ 8T-SRAM Crossbar}
\label{tab:sram128}
\includegraphics[width=\linewidth]{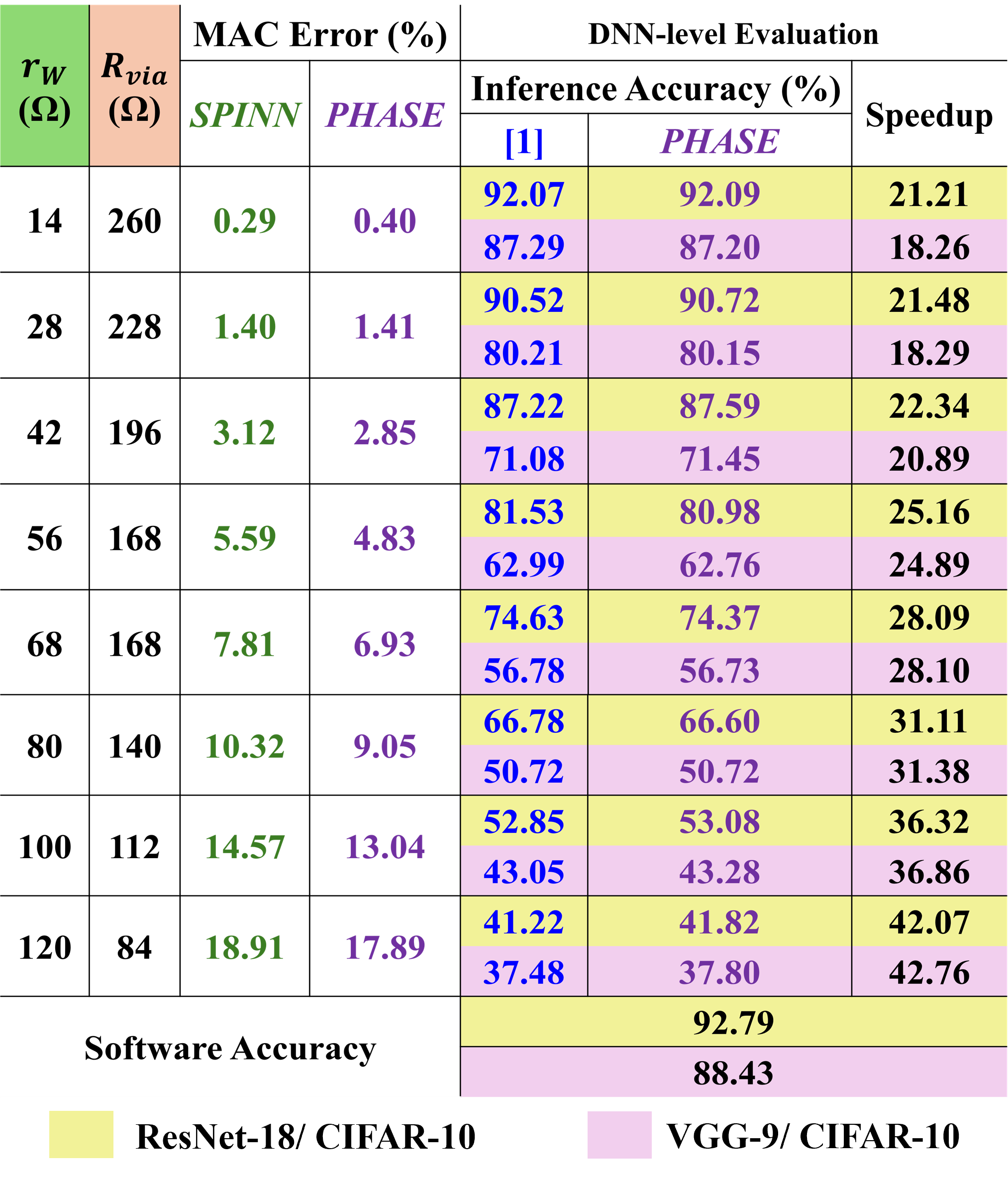}
\end{minipage}
\vspace{-4mm}
\end{table*}

\vspace{-2mm}
\subsection{\texorpdfstring{$128\times128$ 8T-SRAM Crossbar: Impact of $r_W$ and $R_{via}$}
{128x128 8T-SRAM Crossbar: Impact of rW and Rvia}}
\label{sec:sram128}
Since a $128\times128$ array exhibits stronger interactions between cell nonlinearity and interconnect parasitics than a $64\times64$ array, greater network capacity is required to maintain prediction accuracy. Therefore, we add a second hidden layer to each network, with the same number of neurons as its first hidden layer. \textit{X--PINN} in \textit{SPINN} uses $2(128)+2$ input neurons, while \textit{X--PINN}$_{\mathrm{TOP}}$ and \textit{X--PINN}$_{\mathrm{BOT}}$ in \textit{PHASE} each use $128+2$. The networks are trained over the same 2500 $(r_W,R_{via})$ design points as in Section~\ref{sram_64}, with \textit{X--PINN} in \textit{SPINN} using 5000 training input--weight pairs $(\mathbf A,\mathbf W)$, where $\mathbf A,\mathbf W\in\{0,1\}^{128}$. $V_{WL}=0.45$ V and $V_{BL}=0.25$ V. MAC prediction errors are evaluated using the same number of test vectors as in Section~\ref{sram_64}. The results, summarized in Table~\ref{tab:sram128}, display the following trends:
\begin{enumerate}
    \item The MAC prediction errors of both \textit{SPINN} and \textit{PHASE} stay within 5\% at lower $r_W$. Even at higher $r_W$, their errors are much smaller than \textit{X--MLP} (not shown).
    \item \textit{PHASE} outperforms \textit{SPINN} in terms of accuracy at almost all design points. The larger array with more severe non-idealities makes it increasingly challenging for \textit{X--PINN} to learn the underlying crossbar physics over the large space of possible $(\mathbf A,\mathbf W)$ combinations. In contrast, \textit{ROPE} in \textit{PHASE} reduces this learning burden, resulting in a more robust \textit{SCOPE} initialization.
    \item Compared to the $64\times64$ array, larger non-idealities in $128\times128$ result in an increase in MAC prediction errors.
    \item For both \textit{SPINN} and \textit{PHASE}, the errors predominantly occur at higher MAC values ($>56$), which are infrequent in 4-bit DNNs due to their inherent sparsity. Moreover, the MAC outputs deviate from those obtained using~\cite{11008637} by at most $\pm1$. Consequently, crossbar-level MAC error rates do not proportionally translate to inference-accuracy errors. \textit{PHASE} predicts accuracy within 0.60\% of~\cite{11008637} for ResNet-18 and 0.37\% for VGG-9 on CIFAR-10.
    \item The runtimes of \textit{SPINN} and \textit{PHASE} nearly double from the $64\times64$ array due to the added hidden layer and larger matrix operations. \textit{PHASE} runs $2.35\times$ faster than \textit{SPINN} and provides speedups of $28.47\times$ and $27.68\times$ over~\cite{11008637} for ResNet-18 and VGG-9 on CIFAR-10, respectively.
\end{enumerate}
Overall, \textit{PHASE} achieves MAC prediction accuracy comparable to/ better than \textit{SPINN} while being over $2\times$ faster. Therefore, all subsequent studies are performed using \textit{PHASE}.

\vspace{-3mm}
\subsection{Capturing Process Variations in 8T-SRAM using PHASE}
Process variations introduce cell-to-cell variability in the current-voltage characteristics. Consequently, the conductance of each cell deviates from its nominal value, leading to inaccurate MAC outputs. To abstract such conductance variations, we perturb the G-voltage of the $i^{\mathrm{th}}$ cell by $\Delta V_{G,i}$ and model it as a zero-mean normal distribution, i.e., $\Delta V_{G,i} \sim \mathcal{N}(0,\sigma^2)$. Let $\mathbf{\Delta V}_{G} = [\Delta V_{G,1} \dots \Delta V_{G,N}]^T$ denote the perturbation of all the cells in a column. Accordingly, the nominal G-voltage vector $V_{WL}\mathbf A$ is replaced by the effective G-voltage vector:
\begin{equation}
    \mathbf{V}_G^{eff}=V_{WL}\mathbf{A}+\mathbf{\Delta V}_{G}.
    \label{eq:spatial}
\end{equation} 

To account for process variations within \textit{PHASE}, $\mathbf{V}_G^{eff}$ is incorporated into its following equations:
\begin{enumerate}
    \item ${\mathbf V}_{GS}^{\mathrm{PINN}}$ in (\ref{eq:pinn_start}), impacting the physics residual in (\ref{eq:pinn_end}) and hence, the predictions of \textit{X--PINN}$_{\mathrm{TOP}}$ and \textit{X--PINN}$_{\mathrm{BOT}}$. Accordingly, both \textit{X--PINN}$_{\mathrm{TOP}}$ and \textit{X--PINN}$_{\mathrm{BOT}}$ are augmented with $N$ input neurons corresponding to $\mathbf{\Delta V}_{G}$, increasing the total count to $2N$.
    \item $V_{WL}\mathbf{A}$ in (\ref{eq:change1}), $V_{WL}\mathbf{A}_{\mathrm{TOP}}^{DP}$ in (\ref{eq:change2}), and $V_{WL}\mathbf{A}_{\mathrm{BOT}}^{DP}$ in (\ref{eq:i_bot}) are replaced by $(V_{WL}\mathbf{A}+\mathbf{\Delta V}_{G})$, $(V_{WL}\mathbf{A}_{\mathrm{TOP}}^{DP}+\mathbf{\Delta V}_{G})$, and $(V_{WL}\mathbf{A}_{\mathrm{BOT}}^{DP}+\mathbf{\Delta V}_{G})$, respectively.
    \item These alterations propagate to $\mathbf{K}_S$, $\mathbf{K}_D$, and the reconstructed voltages, $\mathbf{V}_S^{\mathrm{R}}$ in (\ref{eq:piano1}) and $\mathbf{V}_D^{\mathrm{R}}$ in (\ref{eq:piano2}), making the \textit{ROPE}-produced initialization variation-aware.
    \item Within \textit{SCOPE}, $\mathbf{V}_{G}^{\mathrm{ideal}}$ in (\ref{eq:change3}) is modified to $(\mathbf{V}_{G}^{\mathrm{ideal}} + \Delta\mathbf{V}_{G})$, propagating its impact to:
    \begin{enumerate}
        \item (\ref{eq:lut1})--(\ref{eq:lut2}), consequently to the cell sensitivities in (\ref{eq:change4}) and (\ref{eq:change5}), and the feedback matrix $\mathbf{B}$ in~(\ref{eq:new_B}).
        \item $\mathbf{I}^{\mathrm{ideal}}$ in (\ref{eq:rram_rd2}), and hence the \textit{SCOPE} results.
    \end{enumerate}
\end{enumerate}
Thus, rather than abstracting variations merely as a lumped perturbation to the column current, \textit{PHASE} \textit{self-consistently} solves the crossbar equations with the cell-specific G-voltage shifts incorporated throughout, thereby improving the fidelity of variation-aware predictions.

We study the accuracy degradation of VGG-9 on CIFAR-10 when mapped onto a $64\times64$ 8T-SRAM crossbar. \textit{X-PINN}$_{\mathrm{TOP}}$ and \textit{X-PINN}$_{\mathrm{BOT}}$, each comprising 128 input neurons and a fully connected hidden layer with 500 neurons, are trained using 2500 $\Delta\mathbf V_G$ vectors, with 50 vectors sampled at each of 50 uniformly spaced $\sigma$ values over 0--30~mV. Table~\ref{fig:vth} shows the inference accuracies for $\sigma=10$, $20$, $30$~mV, and $40$ mV (extrapolation). \textit{PHASE} closely matches~\cite{11008637} across all four cases, with the accuracy deviation remaining within 0.37\%. As expected, increasing variation ($\sigma$) degrades inference accuracy.

\begin{table}[t]
\centering
\caption{Inference accuracy of VGG-9 on CIFAR-10 for different levels of variation in a $64\times64$ 8T-SRAM array}
\label{fig:vth}
\vspace{-1.8mm}
\includegraphics[width=0.65\columnwidth]{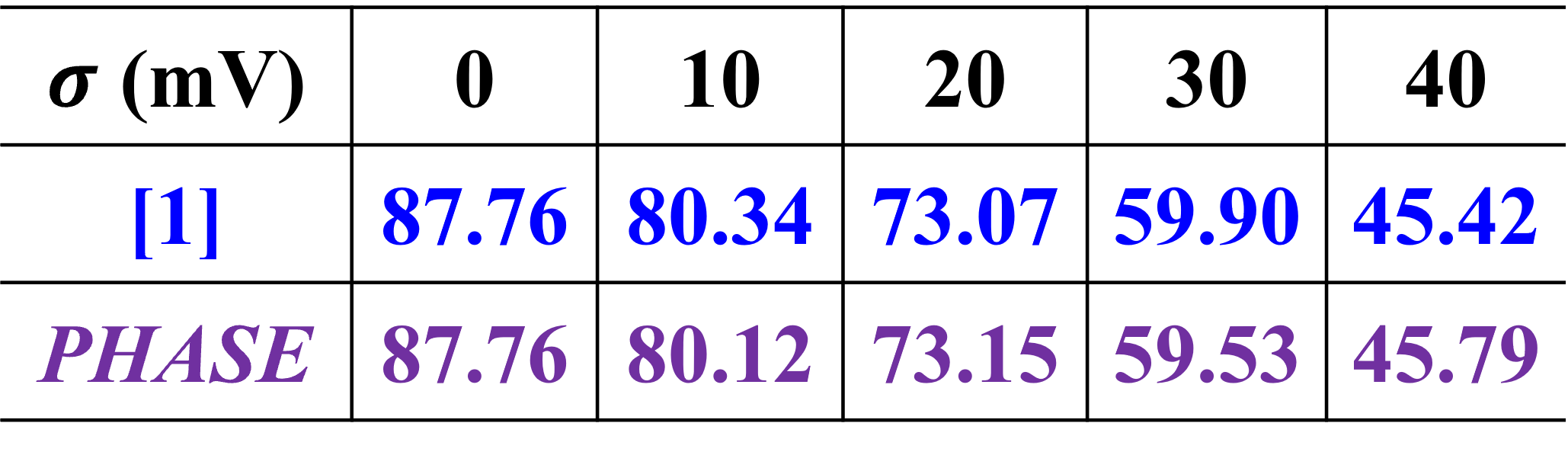}

\vspace{0mm}
\begin{minipage}{\columnwidth}
\footnotesize
\textit{* $V_{WL}=0.45$~V, $V_{BL}=0.25$~V, $r_W=68\ \Omega$, and $R_{via}=168\ \Omega$}
\end{minipage}
\vspace{-6mm}
\end{table}

\section{Design Space Exploration (DSE) using PHASE}
Having validated the \textit{PHASE} framework, we now demonstrate its capabilities through four DSE studies.
\vspace{-3mm}
\subsection{\texorpdfstring{Co-optimization of $V_{WL}$ and $V_{BL}$ in 8T-SRAM-based CiM}
{Co-optimization of VWL and VBL in 8T-SRAM-based CiM}}

Appropriate biasing of the 8T-SRAM cell is critical for MAC and DNN inference accuracy. Biasing that results in a higher maximum cell conductance increases the cell current and exacerbates IR drops, whereas biasing in a lower-conductance regime reduces sense margin and shifts operation to a region of greater sensitivity to voltage perturbations, further amplifying the effect of IR drops. A DSE of $V_{WL}$ and $V_{BL}$ can identify the optimal bias point that balances these competing effects and maximizes DNN inference accuracy.

\begin{figure}
    \centering
    \includegraphics[width=0.9\linewidth]{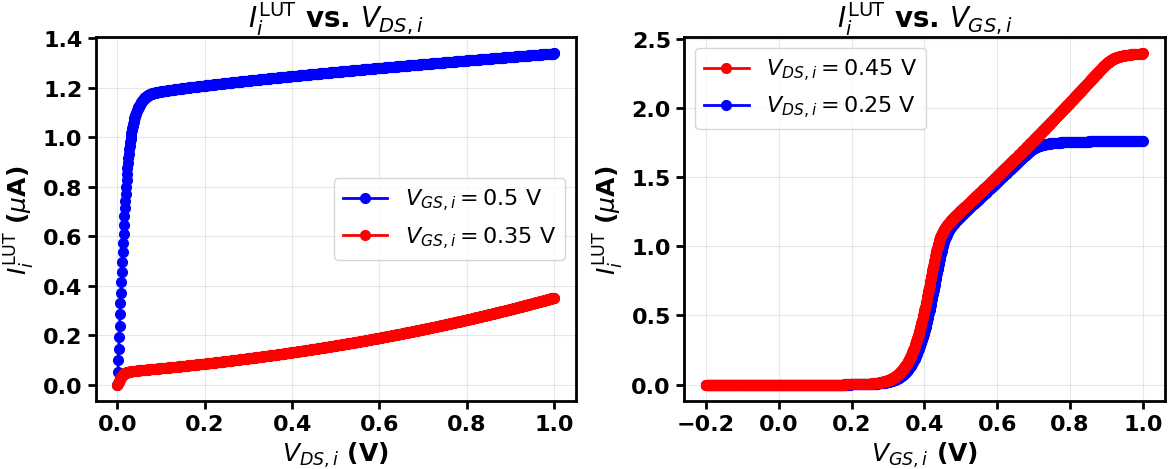}
    \vspace{-2.5mm}
    \caption{$I_i^{\mathrm{LUT}}$--$V_{DS,i}$ and $I_i^{\mathrm{LUT}}$--$V_{GS,i}$ characteristics of the read port of an 8T-SRAM cell storing $W_i=1$ at various values of $V_{GS,i}$ and $V_{DS,i}$.}
    \label{fig:sram_lut}
    \vspace{-2.5mm}
\end{figure}

\begin{figure}
    \centering
    \includegraphics[width=0.85\linewidth]{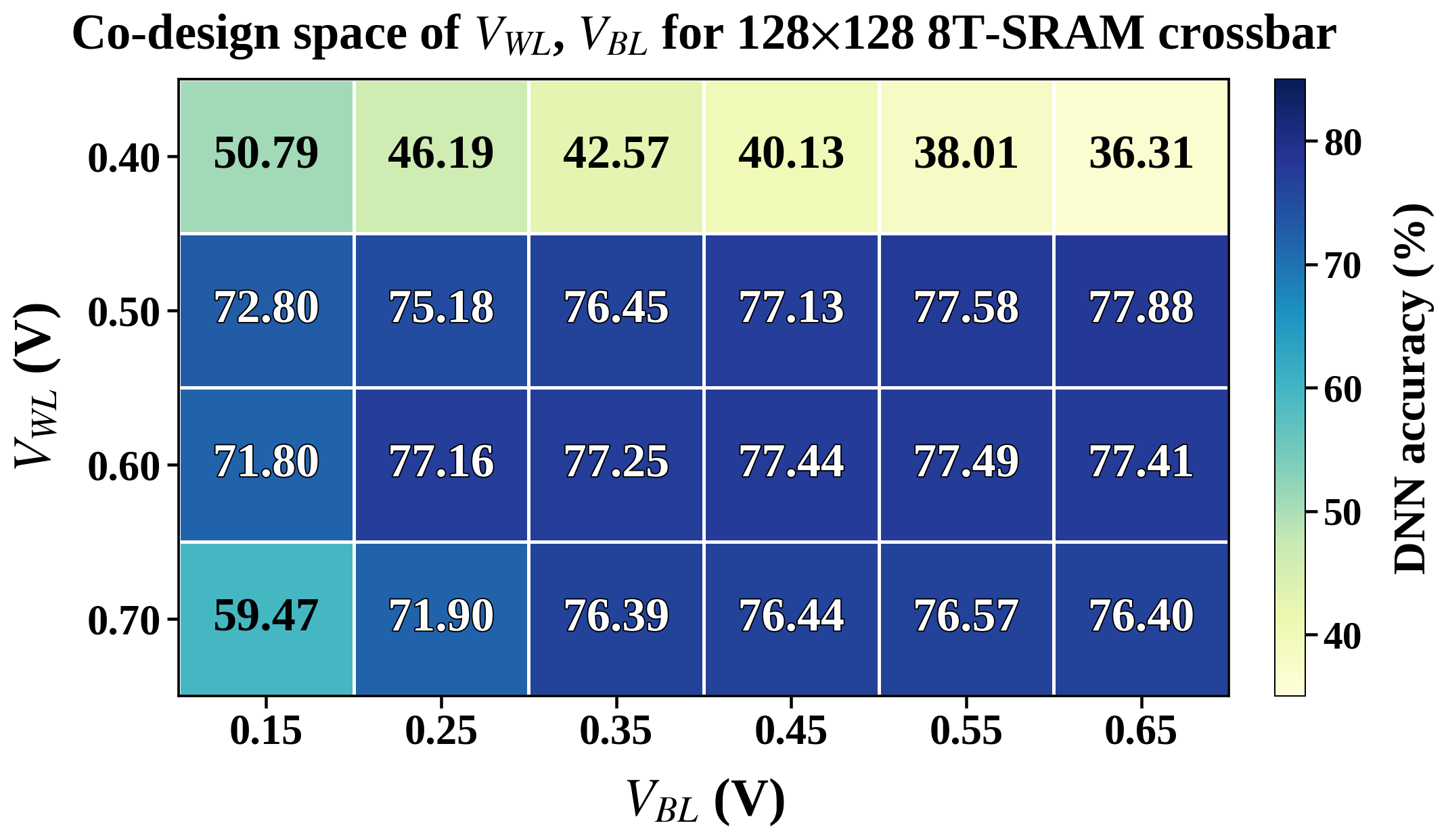}
    \vspace{-4mm}
    \caption{Inference accuracy of ResNet-50 on CIFAR-100 evaluated on a $128\times128$ 8T-SRAM array across the ($V_{WL}$, $V_{BL}$) design space.}
    \label{fig:codesign}
    \vspace{-5mm}
\end{figure}

We perform this co-optimization using \textit{PHASE} for ResNet-50 on CIFAR-100, mapped onto a $128\times128$ 8T-SRAM array with $r_W = 120\ \Omega$ and $R_{via} = 168\ \Omega$. \textit{X--PINN}$_{\mathrm{TOP}}$ and \textit{X--PINN}$_{\mathrm{BOT}}$ use the same architecture as in Section~\ref{sec:sram128}, with $V_{WL}$ and $V_{BL}$ as the design knobs. Both networks are trained on 2500 $(V_{WL},V_{BL})$ design points obtained by uniformly sweeping each from 0.15--0.65~V over 50 values. Fig.~\ref{fig:codesign} shows the inference accuracy across the $V_{WL}$--$V_{BL}$ design space. To relate the accuracy trends to the underlying cell characteristics, Fig.~\ref{fig:sram_lut} shows the $I_i^{LUT}$--$V_{DS,i}$ and $I_i^{LUT}$--$V_{GS,i}$ characteristics of the read port of an 8T-SRAM storing $W_i=1$ at various $V_{GS,i}$ and $V_{DS,i}$ values, respectively. The observed trends are explained below:
\begin{enumerate}
    \item At a low $V_{WL}$ of 0.4~V, the cell operates in a highly sensitive region of the $I_i^{LUT}$--$V_{GS,i}$ curve, where even small IR drop-induced voltage perturbations translate into large current deviations, resulting in poor inference accuracy. Increasing $V_{BL}$ further raises $I_{\mathrm{ON1}} = f^1(V_{WL}, V_{BL})$ (while retaining the high sensitivity) and the associated IR drops, which lower the effective $V_{GS}$ and drive the access transistor closer to threshold, thereby compounding the accuracy degradation.
    \item At an intermediate $V_{WL}$ of 0.5~V, the access transistor receives sufficient gate overdrive. However, at low $V_{BL}$, it operates in the high-sensitivity region of the $I_i^{LUT}$--$V_{DS,i}$ curve, making the cell current susceptible to IR drops. Increasing $V_{BL}$ progressively biases the cell in regions of lower sensitivity (saturation) and simultaneously enhances $I_{\mathrm{ON1}}$ and the ADC sense margin, thereby improving inference accuracy.
    \item At a higher $V_{WL}$ (0.6--0.7~V), raising $V_{BL}$ provides little benefit. Although the larger $I_{\mathrm{ON1}}$ improves the sense margin, the resulting increase in IR drops offsets the gain, leading to the observed accuracy plateau. Moreover, at a given $V_{BL}$, the accuracy at $V_{WL}=0.7$~V is lower than at 0.6~V due to the larger IR drops.
\end{enumerate}
Thus, the optimal operating region spans $V_{WL}$ = 0.5--0.6 V and $V_{BL}$ = 0.45--0.65 V, providing the best trade-off between sense margin, sensitivity to voltage perturbations, and IR drops. A peak inference accuracy of 77.88\% occurs at $V_{WL} = 0.5$~V and $V_{BL} = 0.65$~V. This can be further improved through additional techniques \cite{10933557} and by optimizing other parameters.


\vspace{-3mm}
\subsection{\texorpdfstring{Impact of $V_{BL}$ and Input Bit-Precision on Conductance Drift in 1T-1RRAM}
{Impact of VBL and Input Bit-Precision on Read Disturb in 1T-1RRAM}}
The conductance of an RRAM cell, programmed to encode a weight, drifts under the repeated application of read voltage $V_{BL}$~\cite{9069908}. Successive read cycles progressively alter the filament geometry, with a higher $V_{BL}$ accelerating the drift. This poses a reliability concern in spatial weight-stationary architectures~\cite{7551379}, where the programmed weights may remain fixed throughout inference. For an $N\times N$ weight-stationary crossbar with $P_A$-bit inputs, each cell undergoes $P_ABU$ read cycles, corresponding to a cumulative read stress of $P_ABUT_{\mathrm{MAC}}$, where $T_{\mathrm{MAC}}$ denotes the duration of a single MAC operation. Thus, conductance drift depends on both $V_{BL}$, which controls the drift rate, and input precision, which determines the number of read cycles. While prior work~\cite{9069908} has demonstrated RRAM drift for 2-bit weights and 4-bit inputs, it may not consider rigorous crossbar operation, and the impact of weight--input precision on inference accuracy remains unexplored. We therefore investigate the impact of $V_{BL}$ and bit-precision on long-term DNN inference accuracy.

The RRAM conductance-drift model is adopted from~\cite{9069908}, which models drift as a function of the RRAM voltage and current. In the highest conductance state, where the filament gap length ($g$) reaches its minimum value ($g_{\min}$), repeated read stress increases the filament radius, thereby increasing the maximum conductance. In other conductance states, the filament gap progressively decreases, increasing the cell conductance. The resulting drift causes aggravated IR drops along with incorrect ADC binning, progressively degrading DNN inference accuracy. Further, a higher $V_{BL}$ accelerates both drift mechanisms~\cite{9069908}, leading to faster accuracy degradation.

Since the cell current is negligible for $A_i=0$, we neglect conductance drift during such cycles; thus, only cycles with $A_i=1$ contribute to the \textit{accumulated read-stress time} of cell $i$ ($t_{\mathrm{read},i}$). At cycle $n$,  $t_{\mathrm{read},i}(n)=T_{\mathrm{MAC}}\sum_{k=1}^{n}A_i(k)$. The drift factor of cell $i$ at cycle $n$, denoted by $K_i(n)$, depends on its stored weight $W_i$, its $t_{\mathrm{read},i}(n)$, and the $V_{GS,i}$ and $V_{DS,i}$ experienced during the stress-contributing read cycles. While $V_{GS,i}$ and $V_{DS,i}$ vary across cells due to IR drops, we assume $V_{GS,i}=V_{WL}$ and $V_{DS,i}=V_{BL}$ only for computing the drift factors using the models from~\cite{9069908}, and simulate the 1T-1RRAM cell in SPICE for each stored weight state $W_i$. The extracted cell currents are a function of the accumulated read-stress time $t$, yielding $f^{W_i}(V_{WL},V_{BL},t)$. We compute the time-varying, weight-dependent drift factor $K^{W_i}(t)$ as
\[
K^{W_i}(t)=
\dfrac{f^{W_i}(V_{WL},V_{BL},t)}
{f^{W_i}(V_{WL},V_{BL})}
\Longrightarrow
K_i(n)=K^{W_i}\!\left(t_{\mathrm{read},i}(n)\right)
\]
Rather than treating conductance drift as a perturbation to the column current, we incorporate it directly into the cell-level characteristics by scaling each LUT current by its drift factor $K_i(n)$. The resulting drift-aware LUT current vector is
\begin{equation}
    \mathbf I^{\mathrm{LUT}}_{drift}(n)
    = \mathbf K(n)\odot \mathbf F^{\mathbf W}(\mathbf V_{GS},\mathbf V_{DS}),
    \label{eq:drfit}
\end{equation}
where $\mathbf K(n)=[K_1(n),\ldots,K_N(n)]^T$. Thus, drift-induced changes in cell currents alter the IR drops and, consequently, the cell-specific $V_{GS,i}$ and $V_{DS,i}$. To capture drift through \textit{PHASE} across different $V_{BL}$,~(\ref{eq:drfit}) is incorporated in its following equations:
\begin{enumerate}
    \item $\mathbf I^{\mathrm{LUT}}$ in (\ref{eq:lut}), thereby impacting the physics residual in (\ref{eq:pinn_end}) and the \textit{X--PINN}$_{\mathrm{TOP}}$ and \textit{X--PINN}$_{\mathrm{BOT}}$ predictions. Accordingly, \textit{X--PINN}$_{\mathrm{TOP}}$ and \textit{X--PINN}$_{\mathrm{BOT}}$ are augmented with $N$ input neurons corresponding to $\mathbf K(n)$ and one input neuron for $V_{BL}$, totaling to $(2N+1)$.
    \item The LUT-approximated currents in (\ref{eq:change1})--(\ref{eq:i_bot}). This propagrates to (\ref{eq:ks}) and (\ref{eq:kd}), yielding drift-aware correction coefficients $\mathbf{K}_S^{DP}$ and $\mathbf{K}_D^{DP}$, and consequently the \textit{SCOPE} initialization in (\ref{eq:piano1}) and (\ref{eq:piano2}).
    \item Within \textit{SCOPE}, (\ref{eq:lut1})--(\ref{eq:lut2}) and $\mathbf I^{\mathrm{ideal}}$ in (\ref{eq:rram_rd2}) are modified, which propagate to the sensitivity computation (\ref{eq:change4})--(\ref{eq:change5}) and the feedback matrix $\mathbf{B}$ in (\ref{eq:new_B}).
\end{enumerate}

\begin{figure}
    \centering
    \includegraphics[width=0.97\linewidth]{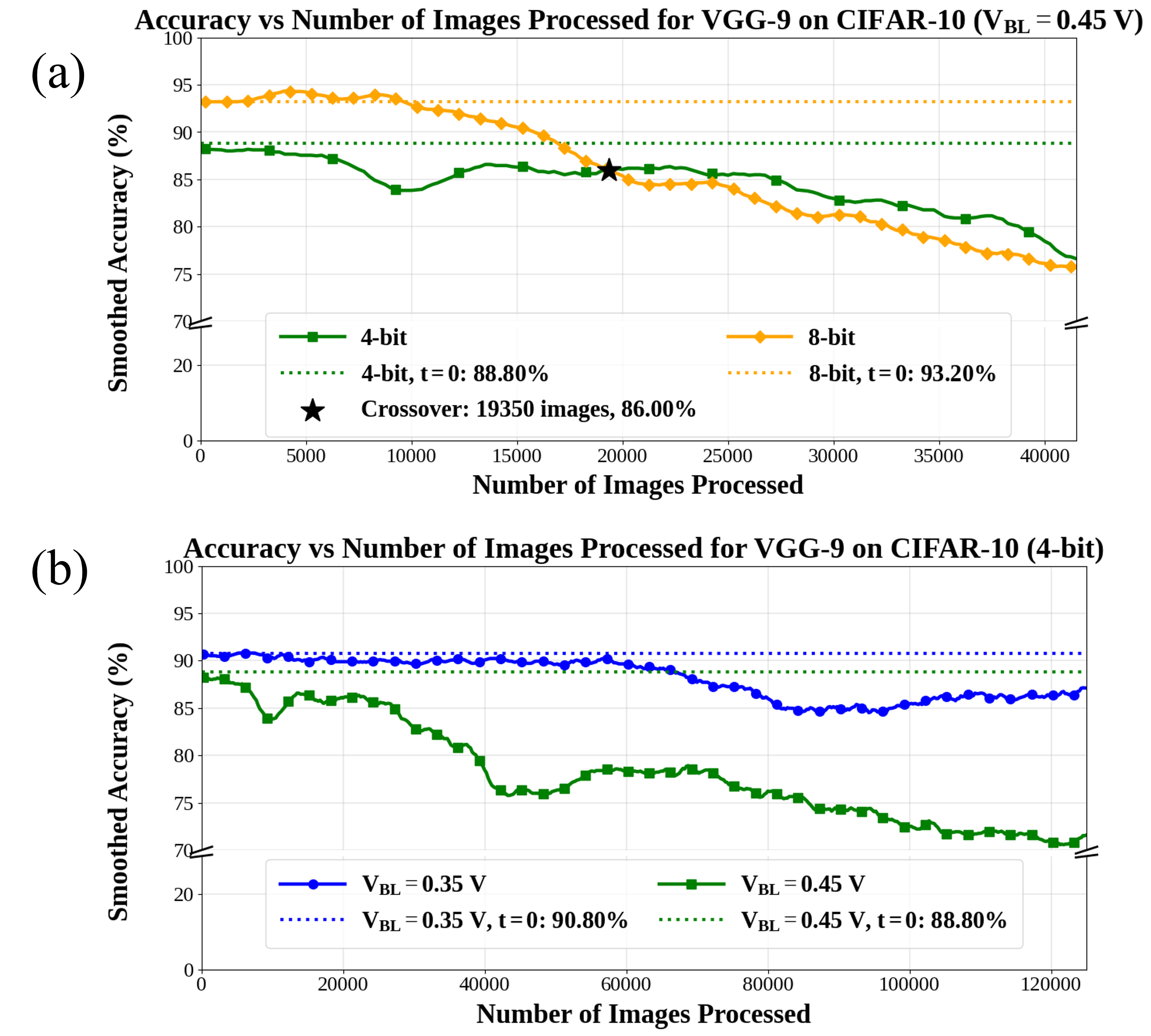}
    \caption{Inference accuracy degradation of VGG-9 under RRAM conductance drift over repeated inference on 300 CIFAR-10 images: (a) impact of precision at $V_{BL}=0.45$~V and (b) impact of $V_{BL}$ at 4-bit weight--input precision.}
    \label{fig:drift}
    \vspace{-4mm}
\end{figure}

We evaluate conductance drift on VGG-9 by repeatedly processing 300 CIFAR-10 images on a $64\times64$ 1T-1RRAM array with a dummy column at $V_{BL}=0.35$ and $0.45$~V for 4- and 8-bit weight--input precisions, with $r_W=68~\Omega$, $R_{via}=168~\Omega$, and $V_{WL}=0.45$~V. Each 4-bit inference requires 6656 MAC cycles ($2\times$ for 8-bit), equivalent to 332.8~$\mu$s (665.6~$\mu$s) at $T_{\mathrm{MAC}}=50$~ns. Drift factors $K^0(t)$ and $K^1(t)$ are extracted from SPICE at both $V_{BL}$ values for up to 44~s of accumulated read stress. $\textit{X--PINN}_{\mathrm{TOP}}$ and $\textit{X--PINN}_{\mathrm{BOT}}$, with $129$ inputs and a 500-neuron hidden layer, are trained on 2500 $\mathbf K$ vectors sampled from $[1,2]^{64}$ to cover the drift range. We observe:
\begin{enumerate}
    \item At $V_{BL}=0.45$~V, Fig.~\ref{fig:drift}(a) shows that 8-bit precision initially achieves 93.2\% accuracy versus 88.8\% for 4-bit. However, its $2\times$ higher read-cycle count per inference increases the accumulated read stress, leading to faster accuracy degradation. After approximately $1.94\times10^4$ inferences, the initial accuracy advantage of 8-bit is lost as both reach 86\% accuracy, with 4-bit achieving higher accuracy thereafter.
    \item For 4-bit precision, Fig.~\ref{fig:drift}(b) shows that after approximately $1.25\times10^5$ image inferences, accuracy at $V_{BL}=0.35$~V decreases from 90.8\% to 86.5\%, compared to 88.8\% to 71\% at $V_{BL}=0.45$~V, demonstrating substantially slower accuracy degradation at reduced $V_{BL}$.
\end{enumerate}

Thus, 4-bit precision eventually outperforms 8-bit under prolonged read stress, while lowering $V_{BL}$ further improves its long-term inference accuracy.

\vspace{-4mm}
\subsection{\texorpdfstring{Co-design of $V_{BL}$ and Multilevel Storage in FeFET}
{Co-design of VBL and Multilevel Storage in 1T FeFET}}
Multilevel storage in FeFET reduces the required crossbar area by storing multiple weight levels within a single device. To explore this capability, we consider a ternary-weight neural network (TWN), whose weights $\{-1,0,+1\}$ are encoded by three states of a Ternary FeFET---\textit{RESET}, \textit{INT}, and \textit{SET}. For CiM compatibility, the weights are mapped to $\{0,1,2\}$~\cite{11202915}.

Ternary-weight storage reduces the separation between adjacent conductance states, making state distinguishability increasingly sensitive to the operating point. This motivates a DSE to evaluate the impact of bias on inference accuracy and assess how this impact differs between the 1T ternary and 2T differential FeFET-based TWN implementations proposed in~\cite{11202915}. To this end, we vary $V_{BL}$ with a fixed $V_{WL}$.

We perform this DSE using \textit{PHASE} to compare 1T ternary and 2T differential FeFET implementations of ResNet-18 with ternary weights (1.58b) and 4-bit activations on CIFAR-100. We use a $64\times64$ array with $V_{WL}=0.36$~V, $r_W=68\ \Omega$, and $R_{via}=168\ \Omega$. Each implementation uses separate $(64+1)$-input \textit{X--PINN}$_{\mathrm{TOP}}$ and \textit{X--PINN}$_{\mathrm{BOT}}$ models, each with a fully connected hidden layer of 250 neurons, trained over 50 $V_{BL}$ values from 0.15--0.65~V. For the 1T-ternary design, we adopt the weight transformation in~\cite{11202915} to reduce IR drops and improve inference accuracy. Table~\ref{tab:fefet} summarizes the trends.

\begin{enumerate}
    \item The 2T FeFET-based design remains largely unaffected by $V_{BL}$. $I_{\mathrm{ON1}}/I_{\mathrm{ON0}}$ remains large at all $V_{BL}$ to prevent the accumulated $I_{\mathrm{ON0}}$ currents from producing false `1' states. Meanwhile, the improved sense margin at higher $V_{BL}$ is offset by increased IR drops, resulting in a nearly constant inference accuracy.
    \item For ternary FeFET, low $V_{BL}$ lowers inference accuracy through reduced sense margin from low cell currents and increased susceptibility to IR drop due to strong $V_{DS}$ dependence. As $V_{BL}$ increases, drain-induced barrier lowering (DIBL) reduces threshold voltage ($V_{TH}$) and increases the overdrive $(V_{GS}-V_{TH})$. In the \textit{RESET} state (subthreshold operation), this exponentially increases $I_{\mathrm{ON0}}$. The \textit{INT} and \textit{SET} states operate in linear/saturation regimes, where their currents increase linearly or as $(V_{GS}-V_{TH})^\alpha$ ($1<\alpha<2$), respectively. Thus, $I_{\mathrm{ON1}}/I_{\mathrm{ON0}}$ reduces, causing the accumulated $I_{\mathrm{ON0}}$ currents to increasingly contribute as false `1' states. Together with increased IR drops, this offsets the improved sense margin and lowers inference accuracy.
\end{enumerate}

\begin{table}[t]
\centering
\begin{minipage}[t]{0.38\columnwidth}
    \centering
    \caption{ResNet-18/CIFAR-100 on $64\times64$ FeFET Crossbar}
    \vspace{-2.5mm}
    \label{tab:fefet}
    \includegraphics[width=\linewidth]{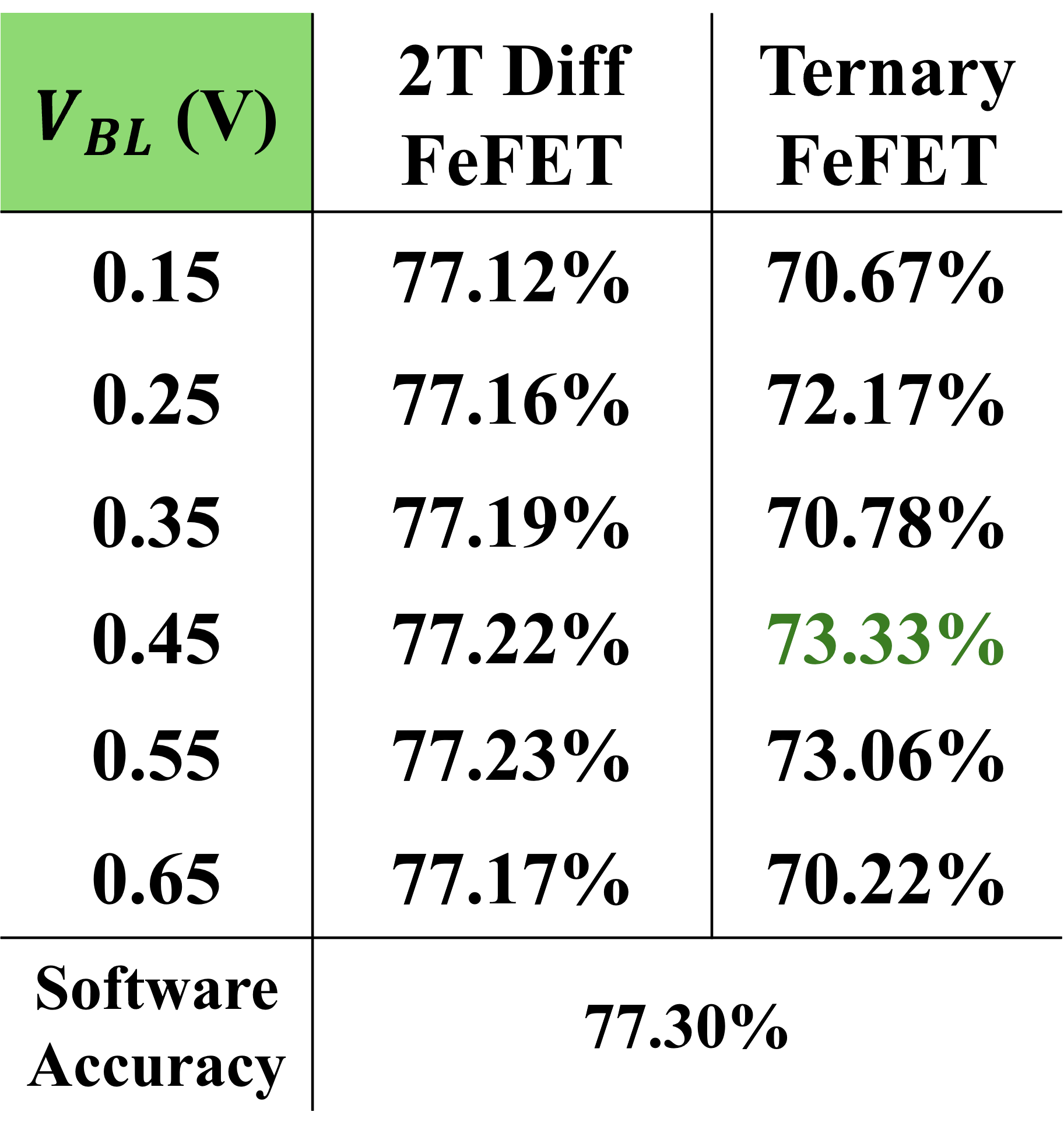}
    \vspace{-10pt}
\end{minipage}
\hfill
\begin{minipage}[t]{0.48\columnwidth}
    \centering
    \caption{ViT-Small/CIFAR-100 on 8T-SRAM Crossbar}
    \vspace{-2mm}
    \label{tab:vit}
    \includegraphics[width=\linewidth]{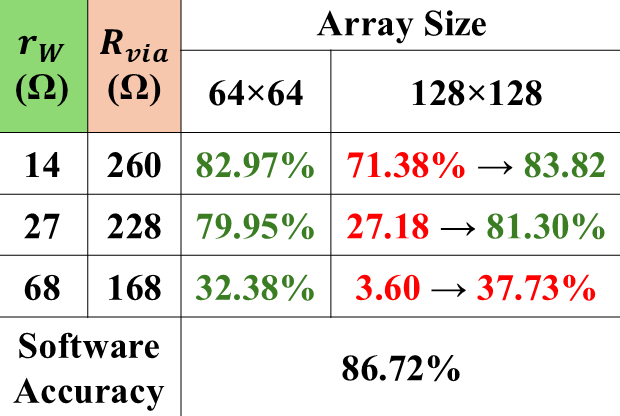}
\end{minipage}
\vspace{-15pt}
\end{table}
Thus, a moderate $V_{BL}=0.45$~V provides the optimal bias for the ternary FeFET implementation, achieving inference accuracy within 3.9\% of the 2T differential counterpart.
\vspace{-3mm}
\subsection{Using PHASE to evaluate Transformer Models}
The time-consuming iterative framework in~\cite{11008637}, although accurate, is practically limited to low-precision convolutional neural networks (CNNs) and has not been extended to transformers. We use \textit{PHASE} to evaluate ViT-Small on CIFAR-100, mapping its fully connected layers onto $64\times64$ and $128\times128$ 8T-SRAM crossbars. For both array sizes, \textit{X--PINN}$_{\mathrm{TOP}}$ and \textit{X--PINN}$_{\mathrm{BOT}}$ retain their respective architectures from Sections~\ref{sram_64} and~\ref{sec:sram128}. Table~\ref{tab:vit} reports the inference accuracies across different $(r_W,R_{via})$ values using 8-bit signed weights and activations, $V_{WL}=0.45$ V, and $V_{BL}=0.25$ V.

ViTs are considerably more susceptible to IR drops than CNNs, with the degradation becoming more pronounced for larger arrays. For instance, the $64\times64$ array retains 79.95\% accuracy at $r_W=27~\Omega$, compared to the 86.72\% software baseline, whereas it drops to 27.18\% for the $128\times128$ array under the same operating conditions. However, Partial Wordline Activation (PWA) of 32~\cite{10933557} (i.e., activating only 32 rows in a cycle) improves the accuracy with the $128\times128$ array substantially from $27.18\%$ to $81.30\%$.
\vspace{-1mm}

\section{Alternate Approaches}
To illustrate the significance of \textit{SCOPE}, we consider two alternate approaches described below. We perform the same baseline study as in Section~\ref{Baseline_ref} using identical test $(\mathbf A,\mathbf W)$ pairs. The resulting MAC prediction errors, evaluated with respect to~\cite{11008637}, are reported in Table~\ref{tab:alternate}.

1. \textit{X--PINN} (\textit{What if we use X--PINN to directly predict the current?}): \textit{X--PINN} retains the same architecture as described in Section~\ref{phase_base} to directly predict $\mathbf{NF}^{\mathrm{PINN}}$ (and hence $\mathbf{I}^{\mathrm{PINN}}$) for each $(\mathbf A,\mathbf W)$ pair. The large number of possible $(\mathbf A,\mathbf W)$ combinations makes this mapping difficult to learn, resulting in an average MAC prediction error of $\sim21.06\%$.

2. \textit{ROPE + LUT} (\textit{What if we use the initial voltage biases from ROPE to look up currents in LUT?}): The \textit{ROPE}-reconstructed profiles $\mathbf V_S^{\mathrm R}$ and $\mathbf V_D^{\mathrm R}$ are used as bias points for looking up the cell-current vector $\mathbf{I}=\mathbf{F}^{\mathbf W}({V_{WL}\mathbf A-\mathbf V_S^{\mathrm R},\mathbf V_D^{\mathrm R}-\mathbf V_S^{\mathrm R}})$ from the LUTs. Although the error remains below 1\% for $V_{BL}\le0.35\ V$ and $r_W\le100\ \Omega$, it increases sharply with stronger non-idealities, reaching $26.51\%$ at $(V_{BL},r_W)=(0.70~\mathrm{V},243~\Omega)$.

These results demonstrate that \textit{SCOPE} is essential for maintaining consistently low MAC prediction error across the evaluated design space.

\begin{table}[t]
\centering
\caption{MAC Prediction Error and Runtime of all techniques}
\label{tab:alternate}
\includegraphics[width=0.95\columnwidth]{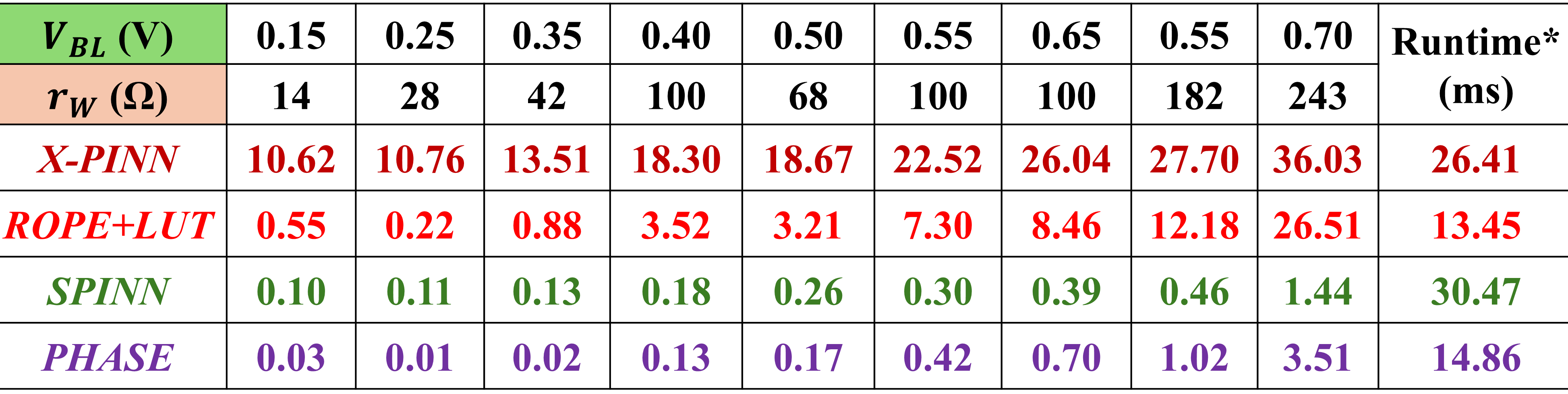}

\vspace{1mm}
{\footnotesize * Runtime for 4,718,592 MAC operations}
\vspace{-10pt}
\end{table}
\vspace{-3mm}
\section{Conclusion}
This work presented \textit{PHASE}, a physics-based analytical+neural model of current-based CiM arrays for rapid DNN accuracy evaluation and DSE that combines the sensitivity-based closed-loop formulation of \textit{SCOPE} with the initial bias estimation of \textit{ROPE} using a reduced-order \textit{X--PINN} and analytical reconstruction of operating points, capturing voltage-dependent device behavior and layout-aware interconnect parasitics without SPICE-generated labeled data. \textit{PHASE} outperformed alternate analytical and neural techniques in speed and accuracy, achieving $24.5\times$ DNN inference speedup over the rigorous framework in~\cite{11008637} with only a $0.34\%$ average inference-accuracy gap. Its efficiency enabled cross-layer DSE across operating points, interconnect parameters, and memory technologies, including process variations, conductance drift, multilevel storage, and transformer evaluation. Overall, \textit{PHASE} provides a fast and accurate framework for DSE and hardware-aware evaluation of current-based CiM accelerators.
\vspace{-2mm}

\section*{Acknowledgments}
This work was supported by the Center for the Co-Design of Cognitive Systems (CoCoSys) and NSF. The authors thank Imtiaz Ahmed (Purdue) for helpful discussions.

\bibliographystyle{IEEEtran}
\bibliography{references}

@ARTICLE{8863962,
  author={Lu, Zongqing and Rallapalli, Swati and Chan, Kevin and Pu, Shiliang and Porta, Thomas La},
  journal={IEEE Transactions on Mobile Computing}, 
  title={Augur: Modeling the Resource Requirements of ConvNets on Mobile Devices}, 
  year={2021},
  volume={20},
  number={2},
  pages={352-365},
  doi={10.1109/TMC.2019.2946538}}

@article{10.1145/3007787.3001140,
author = {Chi, Ping and Li, Shuangchen and Xu, Cong and Zhang, Tao and Zhao, Jishen and Liu, Yongpan and Wang, Yu and Xie, Yuan},
title = {PRIME: a novel processing-in-memory architecture for neural network computation in ReRAM-based main memory},
year = {2016},
issue_date = {June 2016},
publisher = {Association for Computing Machinery},
address = {New York, NY, USA},
volume = {44},
number = {3},
issn = {0163-5964},
doi = {10.1145/3007787.3001140},
journal = {SIGARCH Comput. Archit. News},
month = jun,
pages = {27–39},
numpages = {13}
}

@article{Xiao_2022,
   title={On the Accuracy of Analog Neural Network Inference Accelerators},
   volume={22},
   ISSN={1558-0830},
   DOI={10.1109/mcas.2022.3214409},
   number={4},
   journal={IEEE Circuits and Systems Magazine},
   publisher={Institute of Electrical and Electronics Engineers (IEEE)},
   author={Xiao, T. Patrick and Feinberg, Ben and Bennett, Christopher H. and Prabhakar, Venkatraman and Saxena, Prashant and Agrawal, Vineet and Agarwal, Sapan and Marinella, Matthew J.},
   year={2022},
   pages={26–48} }

@ARTICLE{9108292,
  author={Jain, Shubham and Sengupta, Abhronil and Roy, Kaushik and Raghunathan, Anand},
  journal={IEEE Transactions on Computer-Aided Design of Integrated Circuits and Systems}, 
  title={RxNN: A Framework for Evaluating Deep Neural Networks on Resistive Crossbars}, 
  year={2021},
  volume={40},
  number={2},
  pages={326-338},
  doi={10.1109/TCAD.2020.3000185}}

@article{10.1063/5.0168089,
    author = {Le Gallo, Manuel and Lammie, Corey and Büchel, Julian and Carta, Fabio and Fagbohungbe, Omobayode and Mackin, Charles and Tsai, Hsinyu and Narayanan, Vijay and Sebastian, Abu and El Maghraoui, Kaoutar and Rasch, Malte J.},
    title = {Using the IBM analog in-memory hardware acceleration kit for neural network training and inference},
    journal = {APL Machine Learning},
    volume = {1},
    number = {4},
    pages = {041102},
    year = {2023},
    month = {11},
    issn = {2770-9019},
    doi = {10.1063/5.0168089},
    eprint = {https://pubs.aip.org/aip/aml/article-pdf/doi/10.1063/5.0168089/19848543/041102_1_5.0168089.pdf},
}

@INPROCEEDINGS{9218688,
  author={Chakraborty, Indranil and Fayez Ali, Mustafa and Eun Kim, Dong and Ankit, Aayush and Roy, Kaushik},
  booktitle={2020 57th ACM/IEEE Design Automation Conference (DAC)}, 
  title={GENIEx: A Generalized Approach to Emulating Non-Ideality in Memristive Xbars using Neural Networks}, 
  year={2020},
  volume={},
  number={},
  pages={1-6},
  doi={10.1109/DAC18072.2020.9218688}}

@ARTICLE{7984877,
  author={Xia, Lixue and Li, Boxun and Tang, Tianqi and Gu, Peng and Chen, Pai-Yu and Yu, Shimeng and Cao, Yu and Wang, Yu and Xie, Yuan and Yang, Huazhong},
  journal={IEEE Transactions on Computer-Aided Design of Integrated Circuits and Systems}, 
  title={MNSIM: Simulation Platform for Memristor-Based Neuromorphic Computing System}, 
  year={2018},
  volume={37},
  number={5},
  pages={1009-1022},
  doi={10.1109/TCAD.2017.2729466}}

@misc{luquin2025rapidaccuratetilecircuitdevice,
      title={Rapid yet accurate Tile-circuit and device modeling for Analog In-Memory Computing}, 
      author={J. Luquin and C. Mackin and S. Ambrogio and A. Chen and F. Baldi and G. Miralles and M. J. Rasch and J. Büchel and M. Lalwani and W. Ponghiran and P. Solomon and H. Tsai and G. W. Burr and P. Narayanan},
      year={2025},
      eprint={2506.00004},
      archivePrefix={arXiv},
      primaryClass={cs.AR}, 
}

@INPROCEEDINGS{7551379,
  author={Shafiee, Ali and Nag, Anirban and Muralimanohar, Naveen and Balasubramonian, Rajeev and Strachan, John Paul and Hu, Miao and Williams, R. Stanley and Srikumar, Vivek},
  booktitle={2016 ACM/IEEE 43rd Annual International Symposium on Computer Architecture (ISCA)}, 
  title={ISAAC: A Convolutional Neural Network Accelerator with In-Situ Analog Arithmetic in Crossbars}, 
  year={2016},
  volume={},
  number={},
  pages={14-26},
  doi={10.1109/ISCA.2016.12}}

@ARTICLE{10933557,
  author={Victor, Jeffry and Wang, Chunguang and Kumar Gupta, Sumeet},
  journal={IEEE Transactions on Circuits and Systems I: Regular Papers}, 
  title={Memory Technologies for Crossbar Array Design: A Comparative Evaluation of Their Impact on DNN Accuracy}, 
  year={2025},
  volume={72},
  number={10},
  pages={5708-5721},
  doi={10.1109/TCSI.2025.3550314}}

@INPROCEEDINGS{9467160,
  author={Chen, Xinkang and Lo, Chun-Li and Johnson, Mark C. and Chen, Zhihong and Gupta, Sumeet K.},
  booktitle={2021 Device Research Conference (DRC)}, 
  title={Modeling and Circuit Analysis of Interconnects with TaS2 Barrier/Liner}, 
  year={2021},
  volume={},
  number={},
  pages={1-2},
  doi={10.1109/DRC52342.2021.9467160}}

@ARTICLE{7448912,
  author={Jiang, Zizhen and Wu, Yi and Yu, Shimeng and Yang, Lin and Song, Kay and Karim, Zia and Wong, H.-S. Philip},
  journal={IEEE Transactions on Electron Devices}, 
  title={A Compact Model for Metal–Oxide Resistive Random Access Memory With Experiment Verification}, 
  year={2016},
  volume={63},
  number={5},
  pages={1884-1892},
  doi={10.1109/TED.2016.2545412}}

@article{CLARK2016105,
title = {ASAP7: A 7-nm finFET predictive process design kit},
journal = {Microelectronics Journal},
volume = {53},
pages = {105-115},
year = {2016},
issn = {1879-2391},
doi = {https://doi.org/10.1016/j.mejo.2016.04.006},
author = {Lawrence T. Clark and Vinay Vashishtha and Lucian Shifren and Aditya Gujja and Saurabh Sinha and Brian Cline and Chandarasekaran Ramamurthy and Greg Yeric},
}

@INPROCEEDINGS{6241523,
  author={Sinha, Saurabh and Yeric, Greg and Chandra, Vikas and Cline, Brian and Cao, Yu},
  booktitle={DAC Design Automation Conference 2012}, 
  title={Exploring sub-20nm FinFET design with Predictive Technology Models}, 
  year={2012},
  volume={},
  number={},
  pages={283-288},
  doi={10.1145/2228360.2228414}}

@INPROCEEDINGS{7175620,
  author={Pandey, R. and Agrawal, N. and Arghavani, R. and Datta, S.},
  booktitle={2015 73rd Annual Device Research Conference (DRC)}, 
  title={Analysis of local interconnect resistance at scaled process nodes}, 
  year={2015},
  volume={},
  number={},
  pages={184-184},
  doi={10.1109/DRC.2015.7175620}}

@ARTICLE{11008637,
  author={Malhotra, Akul and Gupta, Sumeet Kumar},
  journal={IEEE Transactions on Circuits and Systems I: Regular Papers}, 
  title={TWINN: Training-Free Weight-Input Flipping for Mitigating Crossbar Non-Idealities in Binary Neural Network Accelerators}, 
  year={2025},
  volume={72},
  number={11},
  pages={7058-7069},
  doi={10.1109/TCSI.2025.3570193}}

@ARTICLE{9069908,
  author={Shim, Wonbo and Luo, Yandong and Seo, Jae-Sun and Yu, Shimeng},
  journal={IEEE Trans. Elec. Dev.}, 
  title={Investigation of Read Disturb and Bipolar Read Scheme on Multilevel RRAM-Based Deep Learning Inference Engine}, 
  year={2020},
  volume={67},
  number={6},
  pages={2318-2323},
  doi={10.1109/TED.2020.2985013}}

@ARTICLE{11202915,
  author={Ahmed, Imtiaz and Malhotra, Akul and Koduru, Revanth and Kumar Gupta, Sumeet},
  journal={IEEE Journal on Exploratory Solid-State Computational Devices and Circuits}, 
  title={1.58-b FeFET-Based Ternary Neural Networks: Achieving Robust Compute-In-Memory With Weight-Input Transformations}, 
  year={2025},
  volume={11},
  number={},
  pages={157-165},
  doi={10.1109/JXCDC.2025.3621160}}

@INPROCEEDINGS{11539379,
  author={Stavrakakis, Konstantinos and Smeele, Bas and Arapidis, Emmanouil and Spyrou, Theofilos and Gebregiorgis, Anteneh and Wong, Stephan and Gaydadjiev, Georgi and Hamdioui, Said},
  booktitle={Design, Automation \& Test in Europe Conf. (DATE)}, 
  title={X-Sim: An Accurate and Scalable Simulator for Memristive Computing-in-Memory Accelerators}, 
  year={2026},
  volume={},
  number={},
  pages={1-7},
  doi={10.23919/DATE69613.2026.11539379}}

@article{https://doi.org/10.1002/aisy.202501046,
author = {Kim, Sojoong and Kim, Yeonwoo and Choi, Woo Young and Koo, Minsuk and Kim, Yoon},
title = {A Fully Integrated Analog Processing-in-Memory System Based on Charge-Trap Flash Synapse Arrays and Successive Integration-and-Rescaling Neurons},
journal = {Advanced Intelligent Systems},
volume = {8},
number = {2},
pages = {e202501046},
doi = {https://doi.org/10.1002/aisy.202501046},
eprint = {https://advanced.onlinelibrary.wiley.com/doi/pdf/10.1002/aisy.202501046},
year = {2026}
}

@ARTICLE{8802267,
  author={Jaiswal, Akhilesh and Chakraborty, Indranil and Agrawal, Amogh and Roy, Kaushik},
  journal={IEEE Transactions on Very Large Scale Integration (VLSI) Systems}, 
  title={8T SRAM Cell as a Multibit Dot-Product Engine for Beyond Von Neumann Computing}, 
  year={2019},
  volume={27},
  number={11},
  pages={2556-2567},
  doi={10.1109/TVLSI.2019.2929245}}

@ARTICLE{10371329,
  author={Sun, Wenyu and Yue, Jinshan and He, Yifan and Huang, Zongle and Wang, Jingyu and Jia, Wenbin and Li, Yaolei and Lei, Luchang and Jia, Hongyang and Liu, Yongpan},
  journal={IEEE Open Journal of the Solid-State Circuits Society}, 
  title={A Survey of Computing-in-Memory Processor: From Circuit to Application}, 
  year={2024},
  volume={4},
  number={},
  pages={25-42},
  doi={10.1109/OJSSCS.2023.3328290}}

@ARTICLE{10417860,
  author={You, Heng and Li, Weijun and Shang, Delong and Zhou, Yumei and Qiao, Shushan},
  journal={IEEE Transactions on Circuits and Systems I: Regular Papers}, 
  title={A 1–8b Reconfigurable Digital SRAM Compute-in-Memory Macro for Processing Neural Networks}, 
  year={2024},
  volume={71},
  number={4},
  pages={1602-1614},
  doi={10.1109/TCSI.2024.3355944}}
\vspace{-8mm}

\begin{IEEEbiography}[{\raisebox{0.5in}{\includegraphics[width=0.8in,height=0.8in,clip]{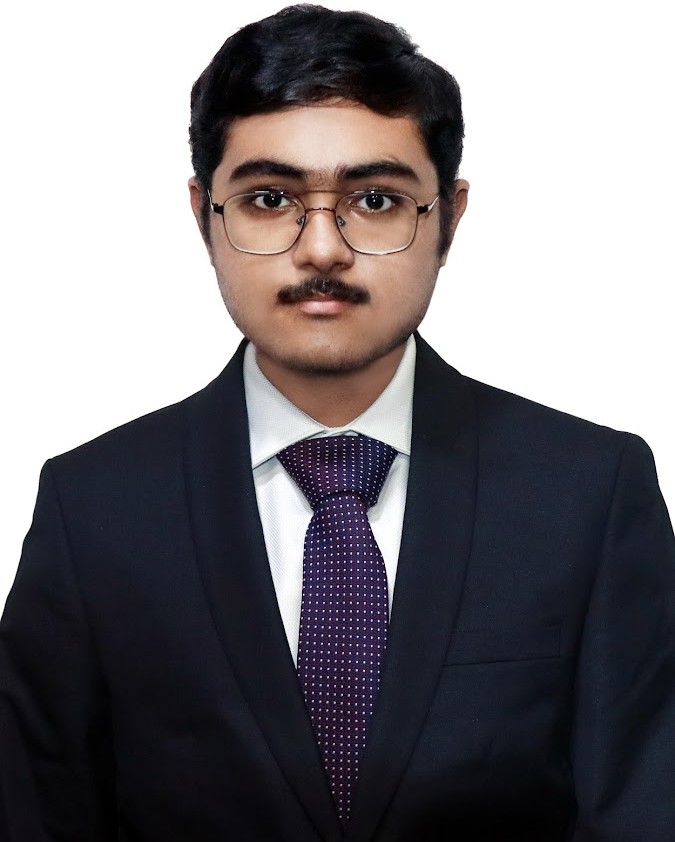}}}]
{Saptashwa Bhattacharjee} is currently pursuing the Ph.D. degree in Electrical and Computer Engineering at Purdue University. His research interests include in-memory computing, AI accelerators, and hardware-aware machine learning.
\end{IEEEbiography}
\vspace{-20mm}

\begin{IEEEbiography}[{\includegraphics[width=1in,height=1.25in,clip,keepaspectratio]{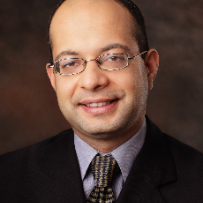}}]
{Sumeet Kumar Gupta} (Senior Member, IEEE) received the Ph.D. degree from Purdue University. He is currently a Professor of Electrical and Computer Engineering at Purdue University. Prior to this, he was an Assistant Professor of Electrical Engineering at The Pennsylvania State University and a Senior Engineer with Qualcomm Inc. He has published over 150 articles in refereed journals and conferences. His research interests include low-power VLSI circuit design, in-memory computing, nanoelectronics and spintronics, device-circuit co-design, and nanoscale device modeling and simulations. He is a Senior Member of EDS. He was a recipient of the DARPA Young Faculty Award in 2016, the Early Career Professorships by Purdue and Penn State in 2021 and 2014, respectively, and the 6th TSMC Outstanding Student Research Bronze Award in 2012. He also received the Magoon Award and the Outstanding Teaching Assistant Award from Purdue University in 2007 and the Intel Ph.D. Fellowship in 2009.
\end{IEEEbiography}

\end{document}